%% file: main.tex
\documentclass[11pt,letterpaper]{article}
\usepackage[T1]{fontenc}
\usepackage[utf8]{inputenc}
\usepackage{lmodern}
\usepackage[margin=0.9in]{geometry}
\usepackage{microtype}
\usepackage{amsmath,amssymb}
\usepackage{graphicx}
\usepackage[table]{xcolor}
\usepackage{booktabs,makecell,multirow,tabularx,array}
\usepackage[numbers,sort&compress]{natbib}
\usepackage{url}
\usepackage[hidelinks]{hyperref}
\graphicspath{{figures/}}
\input{numbers.tex}

\newcommand{\Description}[1]{}


\newcommand{\pct}[1]{\fpeval{round(100*(#1),0)}\%}

\title{Do Re-ranking Weights Selected on Interaction Logs Respect an Accuracy Budget? Evidence from KuaiRec}
\author{Zhe Dong\\University of Maine at Presque Isle}
\date{}

\begin{document}
\maketitle

\begin{abstract}
\input{sections/abstract}
\end{abstract}


\input{sections/introduction}
\input{sections/related}
\input{sections/data}
\input{sections/design}
\input{sections/budget}
\input{sections/agreement}
\input{sections/sensitivity}
\input{sections/discussion}
\input{sections/conclusion}

\bibliographystyle{plainnat}
\bibliography{refs}

\appendix
\input{sections/appendix}

\end{document}

%% file: numbers.tex
\newcommand{\alignOwnExposed}{1.16}

\newcommand{\alignOwnPos}{1.23}

\newcommand{\alignPairHi}{1.14}
\newcommand{\alignPairLo}{1.08}
\newcommand{\alignPairPct}{11}
\newcommand{\alignTruthPos}{1.10}

\newcommand{\allSevenLogThrOne}{\textminus{}0.43}

\newcommand{\bootSevOwn}{0.23}
\newcommand{\calibLogLarger}{58}
\newcommand{\calibNonzero}{182}
\newcommand{\calibPosLogSmaller}{77}
\newcommand{\calibPosN}{91}

\newcommand{\ceilLikedMain}{0.72}
\newcommand{\ceilNdcgDur}{0.90}
\newcommand{\ceilNdcgMain}{0.98}

\newcommand{\ceilSerMain}{0.96}
\newcommand{\costCalLogBase}{0.93}
\newcommand{\costCalLogDur}{0.90}

\newcommand{\costCalLogSmallBase}{0.71}

\newcommand{\costCalPosTrueTop}{0.57}
\newcommand{\costCalTrueBase}{0.68}
\newcommand{\costCalTrueDur}{0.81}
\newcommand{\costCalTrueFine}{0.89}

\newcommand{\costCalUniOneBase}{0.62}
\newcommand{\costMmrLogBase}{0.94}

\newcommand{\costMmrTrueBase}{0.91}

\newcommand{\dblShareMedTruth}{82.9}
\newcommand{\dblShareMedUniOne}{0.1}

\newcommand{\densityPairs}{13.4}

\newcommand{\driftPctLog}{0.19}
\newcommand{\driftPctTruth}{0.51}

\newcommand{\driftSeenShare}{35}

\newcommand{\durCostNCalPos}{28}
\newcommand{\durCostRhoCalPos}{\textminus{}0.96}
\newcommand{\durListRhoTruth}{\textminus{}0.96}
\newcommand{\durLongLogDur}{8.1}

\newcommand{\durLongTruthDur}{3.6}
\newcommand{\durLongTruthMain}{0.24}
\newcommand{\durLongerCalPosPct}{25}

\newcommand{\durRhoLogDur}{\textminus{}0.55}
\newcommand{\durRhoLogMain}{\textminus{}0.29}

\newcommand{\durRhoSimMax}{0.02}
\newcommand{\durRhoSimMin}{\textminus{}0.16}
\newcommand{\durShortBinShareTruth}{1.3}
\newcommand{\durShortLogDur}{10.1}

\newcommand{\durShortTruthDur}{9.2}
\newcommand{\durShortTruthMain}{43.8}

\newcommand{\durSplitDiffSevLog}{13}

\newcommand{\durSplitSevCalPosDense}{0.04}
\newcommand{\durSplitSevCalPosDensePct}{4}
\newcommand{\durSplitSevCalPosLog}{0.37}
\newcommand{\durSplitSevCalPosLogPct}{37}

\newcommand{\durSplitSevLog}{0.21}

\newcommand{\durTauUniSixteen}{0.84}

\newcommand{\expPerUserFive}{166}
\newcommand{\expPerUserOne}{33}

\newcommand{\famRatioLogMaxBase}{0.34}
\newcommand{\famRatioLogMaxThrOne}{1.14}
\newcommand{\famRatioLogMinBase}{0.18}
\newcommand{\famRatioLogMinThrOne}{0.74}

\newcommand{\famRatioTrueMaxThrOne}{0.55}

\newcommand{\feasBigNLog}{68}
\newcommand{\feasBigOverFourLog}{71}

\newcommand{\feasOverFourLog}{53}

\newcommand{\feasOverFourMmrAllLog}{26}
\newcommand{\feasOverTwoLog}{73}

\newcommand{\feasPassLog}{167}

\newcommand{\feasPassMmrAllLog}{33}
\newcommand{\feasSelIsMaxLog}{7}
\newcommand{\feasSelNonzeroLog}{22}
\newcommand{\feasSelNonzeroMmrAllLog}{3}
\newcommand{\feasSelOverFourMmrAllLog}{2}
\newcommand{\feasSmallNLog}{99}
\newcommand{\feasSmallOverFourLog}{5}

\newcommand{\fineCostCalPosNt}{1.25}
\newcommand{\fineCostCalPosOwn}{1.71}
\newcommand{\fineCostCalPosTruth}{0.57}
\newcommand{\fineDurLongerCalPosLogPct}{10}

\newcommand{\fineDurLongerCalPosTruthPct}{25}
\newcommand{\fineDurRhoCalPosLog}{\textminus{}0.41}

\newcommand{\fineDurRhoCalPosTruth}{\textminus{}0.95}

\newcommand{\fineUnderDurRhoCalPos}{0.82}
\newcommand{\flipNdcgLogFull}{0.55}
\newcommand{\flipNdcgLogSmall}{0.34}
\newcommand{\flipNdcgUniOne}{0.28}

\newcommand{\hoBAboveLog}{0.68}
\newcommand{\hoBAboveUniOne}{0.37}

\newcommand{\hoBBelowUniOne}{0.29}

\newcommand{\hoBLossLog}{6.1}

\newcommand{\hoBLossUniOne}{\textminus{}1.3}

\newcommand{\hoBSevDense}{0.02}
\newcommand{\hoBSevLog}{0.35}

\newcommand{\hoBSevUniOne}{0.10}

\newcommand{\hoBZeroUniOne}{0.51}

\newcommand{\hoMaxSevLogAll}{0.48}

\newcommand{\hoMinDiffSevAll}{13}

\newcommand{\hoMinSevLogAll}{0.21}

\newcommand{\hoRegretLog}{1.8}

\newcommand{\hoRegretUniOne}{3.7}

\newcommand{\hoSevDenseFine}{0.03}
\newcommand{\hoSevDenseKTwenty}{0.04}
\newcommand{\hoSevDenseThrOne}{0.01}

\newcommand{\hoSevLogFine}{0.25}
\newcommand{\hoSevLogKTwenty}{0.45}
\newcommand{\hoSevLogSmallBase}{0.17}

\newcommand{\hoSevLogSmallFine}{0.07}

\newcommand{\hoSevLogThrOne}{0.48}

\newcommand{\hoViolLogThrOne}{0.51}

\newcommand{\hoZeroUniOneBase}{0.93}

\newcommand{\hoZeroUniOneFine}{0.91}

\newcommand{\hoZeroUniOneThrOne}{0.65}
\newcommand{\hoZeroUniOneThrThree}{0.99}

\newcommand{\hybSevCalPosFive}{0.06}
\newcommand{\hybSevCalPosOne}{0.31}
\newcommand{\hybSevCalPosSixteen}{0.03}
\newcommand{\hybSevFive}{0.12}
\newcommand{\hybSevOne}{0.21}
\newcommand{\hybSevSixteen}{0.10}

\newcommand{\kTwentyMaxDiff}{0.07}

\newcommand{\logPosShareOne}{33.3}

\newcommand{\logPosShareTwo}{7.8}

\newcommand{\ndcgAllSixMax}{0.06}
\newcommand{\ndcgAllSixMin}{0.02}
\newcommand{\ndcgItemMeanAll}{0.67}
\newcommand{\ndcgItemMeanPos}{0.67}
\newcommand{\ndcgRandomTruth}{0.05}
\newcommand{\negNegPct}{0.50}
\newcommand{\negPosPctMax}{0.73}
\newcommand{\negPosPctMin}{0.69}
\newcommand{\negSparsePopDur}{0.80}
\newcommand{\negSparsePopMain}{0.63}

\newcommand{\negTruthPopDur}{0.49}
\newcommand{\negTruthPopMain}{0.50}

\newcommand{\onebLogDur}{\textminus{}0.14}

\newcommand{\onebLogSmallDur}{0.45}

\newcommand{\onebLogTruthUsersMain}{\textminus{}0.16}
\newcommand{\onebPopOneNegDur}{0.47}

\newcommand{\onebPosOneNegDur}{0.60}

\newcommand{\onebUniOneDur}{0.75}

\newcommand{\onebUniOneNegDur}{0.78}

\newcommand{\ownUsersNoPos}{296}
\newcommand{\ownValPosMed}{2}
\newcommand{\posSevenLogBase}{\textminus{}0.52}
\newcommand{\posSevenLogSmallBase}{0.33}

\newcommand{\posSevenLogThrOne}{\textminus{}0.05}

\newcommand{\posSevenSerLogBase}{\textminus{}0.33}

\newcommand{\posSevenUniOneBase}{0.78}

\newcommand{\ptLossMaxCalPosLog}{23.7}

\newcommand{\ptLossMaxMmrAllLog}{30.0}

\newcommand{\ptLossMaxMmrPosLog}{3.4}

\newcommand{\ptNUniOne}{84}

\newcommand{\ptOverFourCalPosLog}{4}

\newcommand{\ptOverFourLog}{7}

\newcommand{\ptOverFourMmrAllLog}{2}

\newcommand{\ptOverFourNt}{12}
\newcommand{\ptOverFourOwn}{8}

\newcommand{\ptOverTwoCalPosLog}{6}

\newcommand{\ptOverTwoLog}{11}

\newcommand{\ptOverTwoMmrPosLog}{2}

\newcommand{\ptZeroUniOne}{75}

\newcommand{\rqsevBoot}{0.02}

\newcommand{\rqsevLogRuleAtwo}{0.46}

\newcommand{\sensLikedZeroUniOneThrThree}{0.21}

\newcommand{\sensSerLogBase}{0.52}
\newcommand{\sensSerLogDur}{\textminus{}0.01}

\newcommand{\sensSimMaxThrOne}{0.94}
\newcommand{\sensSimMaxThrThree}{0.92}

\newcommand{\sensSimMinThrOne}{0.75}
\newcommand{\sensSimMinThrThree}{0.77}
\newcommand{\sensSpadeLogBase}{0.05}

\newcommand{\spadeHigherCount}{4}
\newcommand{\spadeHitpopRangeLog}{0.79}
\newcommand{\spadeHitpopRangeTruth}{0.55}
\newcommand{\spadeHitpopRhoLog}{\textminus{}0.96}
\newcommand{\spadeHitpopRhoTruth}{\textminus{}0.47}

\newcommand{\spadeTauLogSmall}{0.12}
\newcommand{\splitCalPosDenseN}{1,400}

\newcommand{\splitCalPosLogModelsMin}{3}
\newcommand{\splitCalPosLogModelsModal}{4}

\newcommand{\splitDenseSixSev}{0.05}

\newcommand{\splitDenseSixSevNonzeroPct}{6}

\newcommand{\splitGainDense}{0.021}
\newcommand{\splitGainLog}{0.013}

\newcommand{\splitGainUniOne}{0.003}

\newcommand{\splitLogSixSevCalPos}{0.56}

\newcommand{\splitNtMatchedSevNonzeroPct}{49}

\newcommand{\splitNtSevCalPos}{0.69}

\newcommand{\splitOwnSameSevCalPos}{0.54}

\newcommand{\splitOwnSevCalPos}{0.55}
\newcommand{\splitOwnSevCalPosPct}{55}
\newcommand{\splitOwnSevNonzeroPct}{60}
\newcommand{\splitOwnZero}{0.65}

\newcommand{\splitSevCalPosLog}{0.56}
\newcommand{\splitSevCalPosLogMatched}{0.54}

\newcommand{\splitSevCalPosLogPct}{56}

\newcommand{\splitSevDense}{0.05}
\newcommand{\splitSevDensePct}{5}
\newcommand{\splitSevDenseTolFive}{0.03}
\newcommand{\splitSevDenseTolOne}{0.09}

\newcommand{\splitSevLog}{0.23}
\newcommand{\splitSevLogMatched}{0.29}
\newcommand{\splitSevLogPct}{23}
\newcommand{\splitSevLogSmall}{0.17}

\newcommand{\splitSevLogTolFive}{0.20}
\newcommand{\splitSevLogTolOne}{0.35}

\newcommand{\splitSevMmrPosLog}{0.01}

\newcommand{\splitSevUniOne}{0.02}

\newcommand{\splitViolDense}{0.20}

\newcommand{\splitViolLog}{0.38}

\newcommand{\splitViolUniOne}{0.04}

\newcommand{\splitZeroMmrAllDense}{0.29}
\newcommand{\splitZeroMmrAllLog}{0.57}

\newcommand{\splitZeroUniOne}{0.93}

\newcommand{\subRandLogBase}{0.37}

\newcommand{\subRandUniOneBase}{0.79}

\newcommand{\tauIldLog}{0.29}

\newcommand{\tauIldUniOneTest}{0.16}

\newcommand{\tauLikedZeroUniOne}{0.69}

\newcommand{\tauNdcgLog}{0.36}

\newcommand{\tauNdcgLogNeg}{0.47}
\newcommand{\tauNdcgLogSmall}{0.69}

\newcommand{\tauNdcgLogSmallNeg}{0.71}
\newcommand{\tauNdcgLogSmallTest}{0.67}
\newcommand{\tauNdcgLogSmallThrOne}{0.67}

\newcommand{\tauNdcgLogTest}{0.67}

\newcommand{\tauNdcgLogTestThrOne}{0.76}

\newcommand{\tauNdcgLogThrOne}{\textminus{}0.14}
\newcommand{\tauNdcgLogThrThree}{0.47}

\newcommand{\tauNdcgPopOneNeg}{0.82}

\newcommand{\tauNdcgPosOneNeg}{0.89}

\newcommand{\tauNdcgUniOne}{0.79}

\newcommand{\tauNdcgUniSixteen}{0.96}

\newcommand{\tauNovLog}{\textminus{}0.01}

\newcommand{\tauSerUniOne}{0.90}

\newcommand{\tauSoneE}{\textminus{}0.16}
\newcommand{\tauSoneEHi}{\textminus{}0.12}
\newcommand{\tauSoneELo}{\textminus{}0.30}

\newcommand{\tauSpadeKLog}{0.54}

\newcommand{\tauSpadeKLogSmall}{0.76}

\newcommand{\tsComparable}{4,494,578}

\newcommand{\tsEarlierPct}{88.5}
\newcommand{\tsSmallFirst}{3 July 2020}
\newcommand{\tsSmallLast}{5 September 2020}
\newcommand{\tsSpanMed}{62}
\newcommand{\tsTrainFirst}{23 June 2020}
\newcommand{\tsTrainLast}{2 September 2020}

\newcommand{\zeroTieUniOne}{58}

%% file: sections/abstract.tex
Teams often tune the weight $\lambda$ of a diversity or calibration re-ranker on offline logs within a small accuracy budget. We check whether such choices keep the budget on KuaiRec's nearly fully observed matrix (1,411 users $\times$ 3,327 videos). For 14 recommenders combined with MMR or calibrated re-ranking, a predefined rule picks the $\lambda$ that maximizes diversity among liked items within a 2\% loss of NDCG@10, and each choice is checked on held-out users (100 random splits). Weights chosen on other users' logs exceed the budget in \pct{\splitViolLog} of checks and twice it in \splitSevLogPct\%, against \pct{\splitViolDense} and \splitSevDensePct\% when chosen on fully observed feedback. Twofold excesses concentrate on calibrated re-ranking of the seven models trained on positive plays (\splitSevCalPosLogPct\% against none). There the logs understate the accuracy cost, especially when re-ranking shifts lists toward longer videos; a duration-adjusted label lowers it only to \durSplitSevCalPosLogPct\% (against \durSplitSevCalPosDensePct\%). Uniform 1\% subsamples show no median understatement but much noise: they rank base models well (Kendall's $\tau=$~\tauNdcgUniOne{} for NDCG; logs \tauNdcgLog{}), yet misjudge the sign of a re-ranker's NDCG effect in \pct{\flipNdcgUniOne} of comparisons. Ranking models rests on large differences; tuning $\lambda$ rests on far smaller ones.

%% file: sections/introduction.tex
\section{Introduction}
\label{sec:intro}

Recommenders that rank items by predicted relevance alone tend to fill their lists with similar, popular items, so many systems add a re-ranking step. Maximal marginal relevance (MMR) penalizes items that resemble those already in the list~\cite{carbonell1998mmr}, and calibrated re-ranking pulls the category mix of the list toward the mix in the user's history~\cite{steck2018calibrated}. Each re-ranker has a weight $\lambda$ that balances predicted relevance against this second goal, and in practice $\lambda$ is chosen offline. Suppose a team chooses it with an accuracy budget. The team first decides how much accuracy it is willing to lose, say 2\% of the mean NDCG obtained without re-ranking ($\lambda=0$). It then evaluates a grid of $\lambda$ values on held-out validation logs and, among the values that stay within the budget, keeps the one with the highest diversity.

The budget is meant to hold for the users who will receive the re-ranked lists, but it is checked on logs. Logs are sparse, because each user has interacted with only a small share of the catalog, and they are not a random sample, because users choose what to play~\cite{marlin2009missing,steck2010mnar} among the items that the platform's own recommender showed them~\cite{chen2023bias}. If the logs misstate how much accuracy the re-ranker costs, a $\lambda$ that keeps the budget on the logs can exceed it on the users' complete feedback. For accuracy metrics, sparsity and biased exposure are known to distort comparisons between models~\cite{bellogin2017biases,canamares2020target}, and so is ranking only a sample of the catalog~\cite{krichene2020sampled}. The cost of re-ranking is a different quantity, the difference in accuracy between two lists produced by the same model, and findings about comparisons between models need not carry over to it.

The logs also decide which admissible $\lambda$ appears to give the most diversity, and beyond-accuracy metrics are hard to measure on logs. Diversity among liked items, for example, can be computed only from items with observed positive feedback and is undefined unless a list contains at least two of them; serendipity and calibration to test-time preferences likewise depend on observed positives. Even metrics that need no test labels, such as intra-list diversity (ILD) and novelty, change when an offline protocol restricts the candidate items, because the lists themselves change. Since the same metrics are used to compare recommenders, these difficulties affect the choice of a model as well as the choice of $\lambda$.

Checking either choice requires feedback on nearly every pair of a fixed set of users and items. KuaiRec~\cite{gao2022kuairec} contains such a matrix: its authors showed nearly every one of 1,411 users nearly every one of 3,327 short videos. We call this matrix fully observed. Two recent studies used it to test how well sparse evaluation ranks models~\cite{parajuli2026convergent,pereira2025reliability,pereira2026sampling}, but only for accuracy metrics; neither examined beyond-accuracy metrics or a tuning decision. Beel~\cite{beel2026ndcg} has proposed that offline evaluations report whether their conclusions, such as which algorithm is selected, hold across defensible evaluation conditions. We treat a chosen $\lambda$ as a conclusion of this kind, and here it survives if the weight chosen on sparse data still stays within its budget under full observation.

We therefore ask two questions.
\begin{description}
\item[RQ1] When $\lambda$ is chosen on sparse validation data by an accuracy-budget rule, does the choice keep its budget under full observation, and how much does it raise diversity among liked items over no re-ranking?
\item[RQ2] How well do accuracy and beyond-accuracy metrics computed on sparse data reproduce the ranking of base recommenders under full observation and the direction in which re-ranking changes each metric, and how does the agreement depend on how feedback is observed and how candidates are built?
\end{description}

We study seven model families, each trained once on the platform's training logs, using all plays or only positive plays. A play is positive, and the video counts as liked by that user, when the user watched it for more than twice its duration. With the two re-rankers, the 14 base models give 28 pairs. For each pair, the rule of the first paragraph chooses $\lambda$ with a 2\% budget, maximizing diversity among the liked items in a list, scored as zero for lists with fewer than two (ILD-Liked0 in Section~\ref{sec:design-metrics}). To check the choices, we split the 1,411 fully observed users into two random halves, 100 times, and use each split in both directions. The rule chooses either on data about the first half, namely its fully observed feedback or sparse subsamples of it, or on the platform's validation logs. The logs are those of other users or those of the first half's own users, which by KuaiRec's construction cover only videos outside the fully observed matrix. Every choice is then evaluated on the fully observed feedback of the second half, whose users had no part in it.

For RQ2 we rank the 14 base models by thirteen metrics on each kind of sparse data and compare the rankings with those under full observation by Kendall's $\tau$~\cite{kendall1945ties}. We also check whether a re-ranker moves each metric, relative to $\lambda=0$, in the same direction under sparse and full observation, and compare three ways of building candidate sets.

Over the 28 pairs and 100 splits, choices made on other users' logs exceed the budget on the held-out half in \pct{\splitViolLog} of the checks. Choices made on fully observed feedback exceed it in \pct{\splitViolDense}, since a weight that meets the budget for one group of about 700 users can miss it for another, but mostly by small margins. Losses of more than twice the budget (over 4\% of NDCG) separate the two more clearly. \splitSevLogPct\% of the choices made on other users' logs lose that much, against \splitSevDensePct\% of those made on fully observed feedback, and the log-based choices also buy less diversity (a mean gain of \splitGainLog{} over $\lambda=0$, against \splitGainDense{}). Large losses concentrate on calibrated re-ranking of the seven positive-trained models: here the weights chosen on other users' logs lose more than twice the budget in \splitSevCalPosLogPct\% of the checks, and those chosen on the first half's own logs in \splitOwnSevCalPosPct\%, whereas those chosen on fully observed feedback never do.

The logs understate how much accuracy calibrated re-ranking costs. At a fixed $\lambda=0.8$, the median model keeps \costCalTrueBase{} of its NDCG at $\lambda=0$ under full observation, but appears to keep \costCalLogBase{} on other users' logs. The understatement is largest where re-ranking replaces short videos with longer ones. Under full observation users rarely watch a long video twice over, so under our label such replacements lose hits. In the logs the share of positive plays falls much less with duration, which suggests that long videos were shown mainly to users who liked them, so the loss looks smaller.

Subsamples that keep a random 1\% of the fully observed matrix err differently. They show no such understatement (\costCalUniOneBase{} at $\lambda=0.8$, against \costCalTrueBase{} under full observation), and they rank the 14 base models by NDCG well, with $\tau=$~\tauNdcgUniOne{} against \tauNdcgLog{} on the logs. Among the seven positive-trained models they keep much of the order ($\tau=$~\posSevenUniOneBase{}), whereas the logs largely reverse it (\posSevenLogBase{}). Yet the same subsamples get the direction of a re-ranker's effect on NDCG wrong for \pct{\flipNdcgUniOne} of the re-ranked configurations: the effect of a re-ranker is far smaller than the differences between models, so data that rank models well can still be too noisy to tune $\lambda$. Under our rule this noise seldom leads to violations, because on such sparse data the diversity objective is mostly flat across weights, so the rule keeps $\lambda=0$ and buys almost no diversity. Among the beyond-accuracy metrics, those that average a property over the liked items in a list, such as the serendipity metric SPADE, rank models poorly on the logs.

Compared with earlier work on this matrix, we add beyond-accuracy metrics and re-rankers, the platform's real logs alongside simulated ones, and a tuning decision checked on users who took no part in it. We also show how KuaiRec's construction limits any evaluation of the fully observed users on their own logs (Section~\ref{sec:data-construction}). After related work and the data and protocol (Sections~\ref{sec:related}--\ref{sec:design}), Sections~\ref{sec:budget} and~\ref{sec:agree} answer RQ1 and RQ2, Section~\ref{sec:sens} checks robustness, and Section~\ref{sec:discussion} discusses consequences and limits. Code and results are released with the paper.

%% file: sections/related.tex
\section{Related Work}
\label{sec:related}

\subsection{Offline evaluation under missing and biased feedback}

Interaction logs are missing not at random: users rate or watch what they choose~\cite{marlin2009missing,steck2010mnar}, and they can choose only among the items that the deployed recommender shows them~\cite{chen2023bias}. Evaluation on such data is biased~\cite{chen2023bias}, and popularity in particular shapes which models look best~\cite{bellogin2017biases}. Data sets with randomized exposure, such as the random test sets of Yahoo!\ R3~\cite{marlin2009missing} and Coat~\cite{schnabel2016treatments}, provide feedback on a small set of randomly exposed user--item pairs. KuaiRec~\cite{gao2022kuairec} went further and collected a nearly complete matrix by inserting a fixed set of videos into users' feeds; its authors showed that data density and exposure bias change how conversational recommenders are ranked.

Two studies have since used KuaiRec's dense matrix to measure how well sparse offline evaluation recovers the ranking of models on the dense matrix. Parajuli et al.~\cite{parajuli2026convergent} evaluated LensKit models on MovieLens and KuaiRec under several sparse designs, varying the relevance threshold, the list length and the candidate set. On KuaiRec, every sparse design produced a ranking that correlated negatively with the dense ranking. Pereira et al.~\cite{pereira2025reliability,pereira2026sampling} simulated uniform, popularity-biased and positivity-biased logging on the dense matrix, removing up to 95\% of its entries, and compared nine strategies for sampling evaluation candidates; the journal version extends the comparison to Coat and Yahoo!\ R3. Both studies measured accuracy only (NDCG, precision, recall and MRR). Our subsampled settings follow their uniform, popularity-weighted and positivity-weighted simulations. Information retrieval has long asked the same question of incomplete relevance judgments: how far they preserve the ranking of systems~\cite{buckley2004incomplete}, with agreement judged by Kendall's $\tau$~\cite{voorhees2000variations}.

\subsection{Candidate sets and sampled metrics}

To save computation or to mimic a known exposure set, offline protocols often rank only part of the catalog: either the items with an observed test interaction, or each positive test item together with a fixed number of negatives sampled from the remaining items. Krichene and Rendle~\cite{krichene2020sampled} showed that sampled metrics can reverse comparisons between models, and Ca\~{n}amares and Castells~\cite{canamares2020target} showed that the choice of target items changes comparisons between models: with all items as targets, popularity-based recommendation ranked above ranking by average rating, and with only test items as targets the order reversed. Ihemelandu and Ekstrand~\cite{ihemelandu2023candidate} and Li et al.~\cite{itemsampling2024tors} examined further sampling designs. These studies concern accuracy metrics. For beyond-accuracy metrics, changing the candidate set also changes which items reach the top of a list, and so alters ILD and novelty even though their formulas use no test labels.

Data splitting is a related choice. Different splitting strategies, such as holding out each user's last item or splitting at one global time point, produce different rankings of models~\cite{meng2020splitting}, and random splits can leak future information into training~\cite{ji2023leakage}. Our log settings use a per-user temporal split, so that each user's validation and test interactions follow the user's training interactions; for comparison with Parajuli et al.\ we also ran their random hold-out of five items per user.

\subsection{Beyond-accuracy metrics and re-rankers}

Kaminskas and Bridge~\cite{kaminskas2016diversity} survey diversity, serendipity, novelty and coverage. Intra-list diversity averages a pairwise distance between the items of a list~\cite{ziegler2005topic}, novelty is commonly the mean self-information of item popularity, and Vargas and Castells~\cite{vargas2011rank} proposed weighting both by relevance and rank. Serendipity has many definitions. A common family counts the relevant items that a primitive (baseline) recommender would not have recommended~\cite{murakami2008serendipity,ge2010beyond}. SPADE~\cite{vente2026spade} instead locates each item by its popularity and its similarity to the user's history. Items that no other item beats on both form a user-specific Pareto front, and a relevant recommended item scores higher the farther it lies from that front. Calibration compares the category distribution of a list with a target distribution through a Kullback--Leibler divergence~\cite{steck2018calibrated,calibration2026survey}; the target is usually the user's history, but in evaluation it can also be the user's relevant test items. Both re-rankers we study are greedy and have a single trade-off weight: MMR~\cite{carbonell1998mmr} penalizes similarity to the items already chosen, and calibrated re-ranking~\cite{steck2018calibrated} penalizes divergence from the category distribution of the user's history.

\subsection{How stable are beyond-accuracy conclusions?}

Daniil et al.~\cite{daniil2024reproducing} reproduced three studies of popularity bias and found that differences in evaluation strategy explained much of their disagreement. Rampisela et al.~\cite{rampisela2026pareto} examined the robustness of Pareto-based joint evaluation of fairness and relevance and found that existing joint measures are not reliable proxies for it. These studies show that beyond-accuracy conclusions can depend on how the evaluation is done, but they could not test which choice agrees with a fully observed reference. We use KuaiRec's matrix as that reference, to check whether weights chosen on sparse data keep their accuracy budget on held-out users, and whether sparse evaluation recovers the ranking of models and the direction in which re-ranking changes each metric.

%% file: sections/data.tex
\section{Data}
\label{sec:data}

\subsection{KuaiRec}
\label{sec:data-kuairec}

KuaiRec~\cite{gao2022kuairec} comes from the short-video platform Kuaishou and consists of two matrices. The \emph{small matrix} records 1,411 users and 3,327 videos with 4,676,570 interactions, a density of 99.6\%. To build it, the KuaiRec authors first selected users and videos with dense interaction records and then, over 15 days, showed each selected user the selected videos with which the user had not yet interacted; the KuaiRec authors attribute the remaining 17,827 missing pairs to users who had blocked the videos' authors. The \emph{large matrix} records 7,176 users and 10,728 videos with 12,530,806 interactions and is only partially observed. It contains all users and videos of the small matrix, but the interactions of the small matrix were removed from it, so that in the large matrix the 1,411 small-matrix users have no records on the 3,327 small-matrix videos (Section~\ref{sec:data-construction}). We use the small matrix as the fully observed reference. The large matrix provides the training data for all models and the logs for our log-based settings.

Each interaction carries a timestamp and a watch ratio, the play time divided by the video's duration. We keep only the first play of each user--video pair, with its timestamp and watch ratio, so that both matrices have one record per pair. The large matrix has 10,300,969 distinct pairs; the surplus rows are exact duplicates (about 7.7\% of all rows) or repeated plays, and left in place they would put 262,543 pairs into both the training and the test segment of our temporal split. For relevance we follow the KuaiRec authors: an interaction counts as positive when its watch ratio exceeds 2. Under this label 4.6\% of the small matrix and 7.7\% of the first plays in the large matrix are positive. Section~\ref{sec:sens} repeats the analyses with thresholds of 1 and 3 and with a label adjusted for duration.

This label depends strongly on video length, because a short video is easy to watch twice. Across the videos of the small matrix, the Spearman correlation between duration and the share of positive interactions is $-0.95$: 17\% of the interactions with the shortest tenth of the videos are positive, against 0.2\% for the longest tenth. Over the first plays of the large matrix the same correlation is only $-0.64$. The weaker dependence in the logs suggests that the platform showed long videos mainly to users likely to watch them repeatedly. If so, a re-ranker that replaces short videos with longer ones loses more hits under full observation than it appears to lose on the logs; Section~\ref{sec:budget-cost} examines whether this happens.

\subsection{Temporal split}

For each user of the large matrix we sort the first plays by time and assign the last 20\% to a test segment, the preceding 10\% to a validation segment and the rest to training. This yields 7,210,626 training, 1,030,102 validation and 2,060,241 test pairs. The median user's interactions span 62 days, and the median user has 16 positive test pairs. All base models are trained on the training segment, and their hyperparameters are selected on the validation segment. The small matrix is never used to train or tune them; it provides the labels for evaluation and, in the fully observed reference settings of Section~\ref{sec:design-settings}, the data on which $\lambda$ is chosen.

\subsection{A consequence of KuaiRec's construction}
\label{sec:data-construction}

The 1,411 fully observed users have no logged records on any of the 3,327 fully observed videos, so all their logged test positives lie outside the fully observed catalog. For the other 5,765 users, by contrast, 74\% of the logged test positives fall on fully observed videos. A natural design, evaluating the fully observed users on their own logs and comparing the result with their fully observed ranking, would therefore score the same users on positives from two disjoint sets of videos. In our data this design ranks the 14 base models by NDCG with an agreement of only $\tau=$~\onebLogTruthUsersMain{} with the fully observed ranking. We therefore evaluate the logs on the 5,765 other users, whose positives do fall on the fully observed videos, and compare their ranking of models with the ranking for the 1,411 fully observed users under full observation. One log setting (Log-Small, Section~\ref{sec:design-settings}) also restricts the other users' logs to the fully observed videos, so that both sides use the same catalog. The price is that the two sides involve different people: the log-based settings measure transfer across user populations as well as the effect of the logging process. For the choice of $\lambda$, a further setting uses the fully observed users' own logs, restricted to the videos outside the fully observed catalog. Any study that pairs the two matrices for the same users faces this disjointness.

The small matrix also overlaps the training period. Its timestamped interactions run from \tsSmallFirst{} to \tsSmallLast{}, longer than the 15 days in which the missing pairs were collected, with a median span of \tsSpanMed{} days per user; our training segment runs from \tsTrainFirst{} to \tsTrainLast{}. Of the \tsComparable{} small-matrix interactions with a timestamp, \tsEarlierPct\% precede the same user's last play in the training segment. The small matrix is therefore a retrospective reference rather than a sample of what happened after training. We use it to compare offline evaluations of fixed, already trained models, not to predict what would happen after deployment.

%% file: sections/design.tex
\section{Evaluation Protocol}
\label{sec:design}

\subsection{Recommenders and re-rankers}
\label{sec:design-models}

We use seven model families: popularity, item mean, item-based and user-based nearest neighbours~\cite{sarwar2001itemknn}, EASE~\cite{steck2019ease}, weighted matrix factorization (WMF)~\cite{hu2008wmf} and BPR~\cite{rendle2009bpr}. Each family is trained on two inputs, all plays and positive plays only, which gives 14 base models. The item-mean model, for example, scores a video by its damped mean watch ratio in the all-plays variant and by the damped share of all its training plays that are positive in the positive variant. A random recommender serves as a sanity check and is excluded from all statistics. Hyperparameters were chosen from small grids by NDCG@10 on the validation segment (Appendix~\ref{app:models}), and each model's scores are then reused in every setting.

In six of the seven families, the model trained on all plays reaches an NDCG@10 of only \ndcgAllSixMin{} to \ndcgAllSixMax{} under full observation, about the level of the random recommender (\ndcgRandomTruth{}). Plays record what the platform chose to show as well as what users liked, so a model trained on all plays partly learns the platform's exposure, which should matter little when nearly every user has seen nearly every video. A model trained on positive plays learns what users watch repeatedly. For the six near-random models, a 2\% budget amounts to an absolute change in NDCG@10 of only \fpeval{round(0.02*\ndcgAllSixMin,4)} to \fpeval{round(0.02*\ndcgAllSixMax,4)}, so we report the seven positive-trained models separately where it matters. The item-mean model is the exception among the all-plays models: its mean watch ratio uses the same signal as the relevance label, and it reaches \ndcgItemMeanAll{}, as high as its positive-trained counterpart.

Each base model is combined with two greedy re-rankers that work on video categories; each video has one to four of 31 coarse categories. Both re-rankers start from the model's 100 highest-scoring items in the candidate set and min--max normalize the scores within this pool, so that the scores of all models span the same range. MMR~\cite{carbonell1998mmr} adds, at each step, the item that maximizes $(1-\lambda)\,s_i - \lambda \max_{j \in S} \mathrm{sim}(i,j)$, where $s_i$ is the normalized score, $S$ the partial list and $\mathrm{sim}$ the Jaccard similarity of category sets; the penalty is zero for the first item. Our $\lambda$ weights the diversity term; in Carbonell and Goldstein's notation it corresponds to $1-\lambda$. Calibrated re-ranking~\cite{steck2018calibrated} adds the item that maximizes $(1-\lambda)\sum_{j \in S \cup \{i\}} s_j - \lambda\, \mathrm{KL}(p \,\|\, \tilde q)$, where $p$ is the category distribution of the user's training plays (a video's weight is split equally among its categories), $q$ that of the list $S \cup \{i\}$, and $\tilde q = (1-\alpha) q + \alpha p$ with $\alpha = 0.01$.

With $\lambda=0$, both re-rankers return the base model's own top 10. To choose $\lambda$ we use a grid of 14 values, from 0 to 0.5 in steps of 0.05 and then 0.6, 0.7 and 0.8, so each base model has 27 distinct configurations: $\lambda=0$ and 13 non-zero values for each re-ranker.

\subsection{Metrics}
\label{sec:design-metrics}

Table~\ref{tab:metrics} lists the metrics, all computed on lists of length $k=10$ and averaged over the users for whom they are defined. Accuracy and feedback-based metrics use the relevance labels of the data being scored, validation or test; list-only metrics use only the list and the training data. Feedback-based metrics are undefined for users with no relevant item among the candidates, and most are computed over the \emph{hits}, the listed items that are relevant. Two of them, ILD-Liked and SPADE, average over the hits and are therefore undefined for lists with too few hits (fewer than two, or none). We pair each with a variant that is defined whenever the user has a relevant candidate: ILD-Liked0 counts a list with fewer than two hits as zero, and SPADE@k sums over the hits and divides by $k$.

For SPADE we follow Section~3 of Vente et al.~\cite{vente2026spade}, who do not specify how to score a list without hits. Item popularity is the training-period play count divided by its maximum; similarity to the user sums a smoothed positive pointwise mutual information ($\alpha=1$) over the user's training history and is min--max scaled per user over the user's candidates; a relevant item's value is its Euclidean distance to the user's Pareto front of popularity and similarity.

\begin{table}[t]
\caption{Metrics ($k=10$). ``Labels'' indicates whether the metric uses test labels. All feedback-based metrics are undefined for users with no relevant item among the candidates.}
\label{tab:metrics}
\small
\begin{tabularx}{\linewidth}{@{}l l X@{}}
\toprule
Metric & Labels & Definition \\
\midrule
\multicolumn{3}{@{}l}{\emph{Accuracy}} \\
NDCG, Recall & yes & Binary-relevance NDCG@10 and recall@10. \\
\addlinespace
\multicolumn{3}{@{}l}{\emph{List-only}} \\
ILD & no & Mean pairwise Jaccard distance between the category sets of the listed items, a distance form of intra-list similarity~\cite{ziegler2005topic}. \\
Novelty (Nov.) & no & Mean self-information $-\log_2\big((n_i+1)/(|U|+1)\big)$ of the listed items, where $n_i$ is the number of users who played item $i$ in training and $|U|$ the number of users. \\
Miscal-Train (Mis-Train) & no & $\mathrm{KL}(p \,\|\, \tilde q)$ between the category distribution of the user's training history and that of the list~\cite{steck2018calibrated}. \\
Coverage (Cov.) & no & Share of the catalog that appears in at least one user's list. \\
\addlinespace
\multicolumn{3}{@{}l}{\emph{Feedback-based beyond-accuracy}} \\
Ser-Pop & yes & Number of hits that are not among the 100 most-played items (training period) of those the user has not seen, divided by $k$; a popularity-baseline instance of unexpected and relevant recommendations~\cite{murakami2008serendipity,ge2010beyond}. \\
SPADE & yes & Mean SPADE value of the hits~\cite{vente2026spade}; undefined without hits. \\
SPADE@k & yes & Sum of the SPADE values of the hits, divided by $k$. \\
ILD-Liked (ILD-Lk) & yes & Mean pairwise distance among the hits; undefined with fewer than two hits. \\
ILD-Liked0 (ILD-Lk0) & yes & As ILD-Liked, but 0 with fewer than two hits. \\
ILD-Rel & yes & Sum of pairwise distances over pairs of hits, divided by the number of item pairs in the list; a binary-relevance simplification of relevance-aware ILD~\cite{vargas2011rank}, without rank discount. \\
Miscal-Test (Mis-Test) & yes & $\mathrm{KL}(p \,\|\, \tilde q)$ with $p$ the category distribution of the user's relevant test items; users with at least three relevant items. \\
\bottomrule
\end{tabularx}
\end{table}

\subsection{Choosing \texorpdfstring{$\lambda$}{lambda}}
\label{sec:design-selection}

Each of the 28 pairs of base model and re-ranker gets its own $\lambda$. The budget $t$ is the largest relative loss in NDCG@10 that a team accepts: 2\% in the main analysis, 1\% and 5\% in Appendix~\ref{app:rq2}. The validation data are whatever data a setting provides for choosing $\lambda$ (Section~\ref{sec:design-settings}), and a configuration is considered only if its NDCG and objective on these data are defined for at least 30 users. The main rule is rule A; rule B replaces its objective with one that can respond to a single hit.
\begin{description}
\item[Rule A] Among the values of $\lambda$ whose validation NDCG is at least $(1-t)$ times the NDCG at $\lambda = 0$, choose the one with the largest ILD-Liked0, breaking ties toward the smaller $\lambda$. If no $\lambda > 0$ meets the budget, keep $\lambda = 0$.
\item[Rule B] The same, with Ser-Pop as the objective.
\end{description}
Rule A rewards diversity among the items a user likes, because diversity among other videos has little value and because the ILD of the whole list would make the objective independent of the labels. The price is that ILD-Liked0 changes with $\lambda$ only for users who have at least two hits in the same list, whereas Ser-Pop can change with a single hit. When few lists contain two hits, every admissible weight can tie with $\lambda=0$, and the tie-break then keeps $\lambda=0$.

A chosen weight $\hat\lambda$ is judged by its true NDCG loss, $100\,[1-\mathrm{NDCG}(\hat\lambda)/\mathrm{NDCG}(0)]$, computed on fully observed labels and relative to the same base model without re-ranking. A choice \emph{exceeds the budget} when this loss is larger than $100t$ percent, and exceeds it \emph{severely} when the loss is more than twice that, above 4\% for the main budget.

To describe what a choice buys, we record whether the rule kept $\lambda=0$ and the change in ILD-Liked0 relative to $\lambda=0$. We also compute \emph{regret}. Let $\lambda^*$ be the value the same rule selects on the fully observed labels of the users on whom the choice is checked, and $J$ the rule's objective on these labels; regret is $100\,[J(\lambda^*)-J(\hat\lambda)]/J(\lambda^*)$. A choice can reach a higher objective value than $\lambda^*$, and so a negative regret, only by exceeding the budget on these users. To explain why choices fail, we use the \emph{cost ratio} $\mathrm{NDCG}(\lambda)/\mathrm{NDCG}(0)$, the share of its NDCG that a model keeps after re-ranking; the higher the ratio, the lower the cost. A higher ratio on validation data than under full observation means that the validation data understate the cost of re-ranking.

The rules, the budgets and the grid of $\lambda$ were fixed before any selection was run. The original objective of rule A, ILD-Liked, reached the 30-user threshold for only 58 of the 126 configurations of the ranking analysis on the log test segment, and we replaced it by ILD-Liked0 before computing any selection outcome (Appendix~\ref{app:rq2}). After the first results, we added the severe-violation share, the held-out check described next and the choices on the fully observed users' own logs.

\subsection{Where \texorpdfstring{$\lambda$}{lambda} is chosen and where it is checked}
\label{sec:design-settings}

The main test separates the users who choose $\lambda$ from the users on whom the choice is checked. We split the 1,411 fully observed users at random into two halves of 705 and 706 users, 100 times, and use each split in both directions: in each direction one half, called A, provides the data for choosing, and the other, called B, is used only for checking. Every choice, whether made on data about half A or on logs, is evaluated on the fully observed labels of half B. Within each direction, all settings are thus checked on the same users, none of whom took part in choosing $\lambda$. Table~\ref{tab:settings} lists the data on which $\lambda$ can be chosen.

Two kinds of choice use half A itself. In \emph{Dense, half A}, $\lambda$ is chosen on all of half A's labels. Almost nothing is missing, so the errors of these choices show how far a budget transfers from one group of about 700 users to another. The subsampled settings choose $\lambda$ on part of half A's labels. Each cell is kept independently with a probability that is constant (\emph{Uniform}), proportional to the video's training-period play count (\emph{Pop}), or proportional to its training-period count of positive plays plus one (\emph{Pos}); the probabilities are capped at 1 and scaled so that the expected share of kept cells equals the target density. Kept positive cells are the known positives, and all other cells count as non-relevant, as in log-based evaluation. Densities are 1\%, 5\% and 16\% for Uniform and 1\% and 16\% for Pop and Pos, each with three random seeds. The large matrix has a density of \densityPairs\% after removing repeated plays, so Uniform~16\% is a random-observation setting of comparable density. The users, items and true labels are those of half A, so any error beyond that of Dense, half A comes from which labels are observed.

Three settings choose $\lambda$ on the validation segment of the platform's logs. \emph{Log-Full} uses the 5,765 users outside the fully observed matrix: their positives are their logged plays with a watch ratio above 2, and their candidates are all 10,728 videos minus those in their training history. \emph{Log-Small} restricts the same users to the 3,327 videos of the reference; these users had already watched \driftSeenShare\% of them on average, and these are removed from their candidates. Both settings also differ from the reference in the logging process, in time and in user population. \emph{Own logs, half A} uses the validation logs of half A's own users, so its users come from the fully observed population. These logs cover only the 7,401 videos outside the fully observed catalog (Section~\ref{sec:data-construction}), so candidates are restricted to those videos, with each model's candidate pool recomputed. Log-Full and Log-Small give one choice per pair, the same in every split, whereas the own-log choice changes with the split. A variant chooses on the own logs of half B, the users on whom the choice is checked.

For each split we average the outcomes over the 28 pairs, then over mask seeds and the two directions, and report the mean over the 100 splits with the 10th to 90th percentile range of the split-level values. Pairs, splits and seeds share data, so these ranges are descriptive and not used for tests.

Two other checks use all 1,411 fully observed users for checking. Applied once to the complete validation data of a setting, the rule makes the single decision a team would make; Section~\ref{sec:budget-point} uses it to show which pairs fail. Applied to 100 bootstrap resamples of the validation users, it gives the results of Appendix~\ref{app:rq2}, whose dense reference (Dense-Boot) is optimistic because it chooses on resamples of the same users on whom it is checked. Further controls for the log-based choices are in Appendix~\ref{app:own}.

\begin{table}[t]
\caption{Settings: who provides the data on which a choice is made or a model is evaluated, and how the data differ from the fully observed reference. The reference row describes all 1,411 users; in the held-out check only half B serves as reference, and the subsampled settings then use half A. Own logs use half A in the main analysis and half B in a variant. ``Seen'' videos are those in the user's training history (and, for the log users, validation history when ranking models).}
\label{tab:settings}
\footnotesize
\begin{tabularx}{\linewidth}{@{}l >{\raggedright\arraybackslash}p{2.25cm} >{\raggedright\arraybackslash}p{2.05cm} >{\raggedright\arraybackslash}p{2.1cm} >{\raggedright\arraybackslash}X@{}}
\toprule
Setting & Users & Items ranked & Labels visible & Differs from the reference in \\
\midrule
Reference & 1,411 fully observed users & all 3,327 & fully observed & --- \\
Log-Full & 5,765 other users & 10,728 minus seen & logged plays (validation or test segment) & exposure, time, population, catalog \\
Log-Small & 5,765 other users & 3,327 minus seen & logged plays on fully observed videos & exposure, time, population, seen videos removed \\
Own logs & fully observed users (a half) & 7,401 other videos minus seen & logged plays (validation segment) & exposure, time, catalog \\
Uniform 1/5/16\% & fully observed users & all 3,327 & random subsample of cells & sparsity only \\
Pop, Pos 1/16\% & fully observed users & all 3,327 & subsample $\propto$ play or positive count & sparsity, item-dependent observation \\
Dense-Boot & resampled fully observed users & all 3,327 & fully observed & user resampling; same users checked \\
Dense, half A & 705 or 706 fully observed users & all 3,327 & fully observed & user composition; other half checked \\
\bottomrule
\end{tabularx}
\end{table}

\subsection{Comparing rankings}
\label{sec:design-agreement}

For RQ2 each sparse setting is evaluated on test data: the test segment of the logs for Log-Full and Log-Small, and a subsample of the labels of all 1,411 fully observed users for Uniform, Pop and Pos. Each setting uses three candidate sets. \emph{Full} ranks every item in the setting's catalog that the user has not seen (Table~\ref{tab:settings}). \emph{Test items} ranks only the items with an observed test interaction, positive or not: the user's logged test plays in the log settings and the kept cells in the subsampled settings. \emph{1+100} ranks, for each user, the known positives together with 100 other candidates per positive, drawn uniformly without replacement (all of them, if fewer remain). The fully observed reference always uses the full candidate set. With full candidates, the subsampled settings produce exactly the reference lists, so their list-only metrics must agree perfectly with the reference, which serves as a correctness check.

For each setting and metric we average over the users for whom the metric is defined, rank the 14 base models by this average, and compare the ranking with the fully observed ranking by Kendall's $\tau_b$~\cite{kendall1945ties}. A model whose metric is defined for fewer than 30 users is dropped from both rankings, and the affected cells are marked with an asterisk. For the log settings we give 95\% percentile intervals from 1,000 bootstrap resamples of users, drawn independently for the log users and the fully observed users; for the subsampled settings we report the mean and range over the three seeds.

We also rank re-ranked configurations, using the coarser grid $\lambda \in \{0.1, 0.3, 0.5, 0.8\}$: with $\lambda=0$ and two re-rankers at four weights, each base model has nine configurations, 126 in all. Besides $\tau$ over the 126 configurations, we record for each of the 112 re-ranked configurations whether its change in a metric relative to the same base model at $\lambda=0$ has the same sign under sparse and full observation.

The fully observed ranking is itself estimated from 1,411 users. To assess how stable this reference is, we split these users into random halves 200 times and compute $\tau$ between the halves. For the 14 base models this split-half agreement is \ceilNdcgMain{} for NDCG and \ceilSerMain{} for Ser-Pop, but only \ceilLikedMain{} for ILD-Liked, whose average rests on the few users with two or more hits.

\subsection{Sensitivity variants}
\label{sec:design-variants}

Section~\ref{sec:sens} repeats both analyses with other relevance labels, list lengths and category granularities. The relevance thresholds of 1 and 3 label 32.4\% and 1.5\% of the fully observed interactions as positive, against 4.6\% at the main threshold of 2; a duration-adjusted label is described in Section~\ref{sec:sens-duration}. Lists of length $k=20$ replace those of length 10. Finer categories, used by the re-rankers and by the category-based metrics, are the second level of the raw category hierarchy: 186 categories in the full catalog, 115 of which occur among the fully observed videos, plus an ``unknown'' category for the 14.5\% of these videos that have none. The label variants change only the evaluation labels; the models are not retrained. All models, re-rankers and metrics are implemented in NumPy, SciPy and PyTorch and run on a single CPU machine.

%% file: sections/budget.tex
\section{Do Selected Weights Respect the Budget?}
\label{sec:budget}

For each of the 28 pairs, rule A chooses $\lambda$ with a 2\% budget. This section asks what the chosen weight costs in accuracy and buys in diversity, mainly for users who took no part in the choice. Section~\ref{sec:budget-split} reports the held-out check and Section~\ref{sec:budget-point} the pairs that fail. Sections~\ref{sec:budget-cost} and~\ref{sec:budget-zero} examine two explanations, a biased estimate of the cost on the logs and a noisy one on uniformly subsampled labels, and Section~\ref{sec:budget-other} turns to regret and other budgets.

\begin{table}[t]
\caption{Choices checked on held-out users: rule A with a 2\% NDCG budget chooses $\lambda$ on half A of the fully observed users (from their fully observed labels or a subsample of them), on the log users, or on the validation logs of half A's own users, and every choice is checked on the fully observed labels of the other half B; settings as in Table~\ref{tab:settings}. Columns: share of choices that keep $\lambda=0$; shares whose true NDCG loss relative to $\lambda=0$ exceeds 2\% and 4\% (twice the budget), over all 28 pairs and for calibrated re-ranking of the seven positive-trained models; mean true NDCG loss in percent (negative values are gains); mean gain in ILD-Liked0 over $\lambda=0$. Means over 100 splits, after averaging over pairs, mask seeds and both directions. Own logs cover only videos outside the fully observed catalog (Section~\ref{sec:data-construction}).}
\label{tab:budget}
\footnotesize
\setlength{\tabcolsep}{4pt}
\begin{tabular}{@{}l *{6}{c}@{}}
\toprule
\input{generated/tab_budget.tex} 
\bottomrule
\end{tabular}
\end{table}

\subsection{Held-out users}
\label{sec:budget-split}

\begin{figure}[t]
\centering
\includegraphics[width=\linewidth]{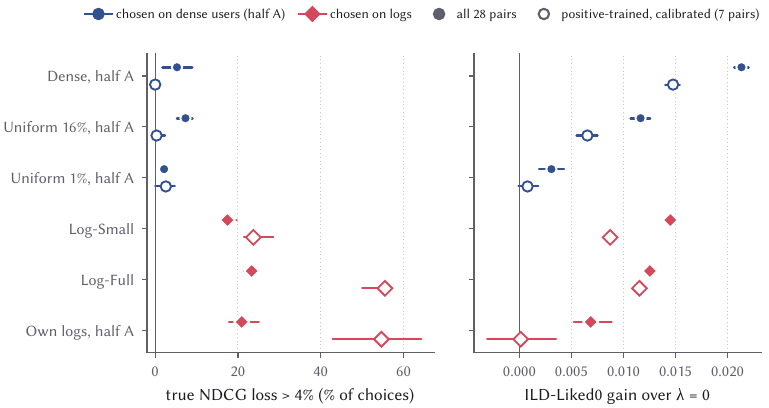}
\Description{Two dot plots with six rows: Dense half A, Uniform 16\% half A, Uniform 1\% half A, Log-Small, Log-Full and Own logs half A, each with a filled marker for all 28 pairs and a hollow marker for calibrated re-ranking of the seven positive-trained models. Left: percentage of choices whose true NDCG loss on half B exceeds 4 percent; filled about 5, 7, 2, 17, 23 and 21; hollow about 0, 0, 3, 24, 55 and 55. Right: gain in ILD-Liked0 over lambda zero; filled about 0.021, 0.012, 0.003, 0.014, 0.013 and 0.007; hollow about 0.015, 0.007, 0.001, 0.009, 0.012 and 0.000. Horizontal lines show the 10th to 90th percentile across 100 splits.}
\caption{Choices checked on held-out users. Rule A with a 2\% budget chooses $\lambda$ on half A of the fully observed users (blue) or on logs (red): those of the other users or, in the bottom row, those of half A's own users; every choice is checked on the fully observed labels of half B. Filled markers: all 28 pairs; hollow markers: calibrated re-ranking of the seven positive-trained models. Points: mean over 100 random splits, each averaged over the pairs, the mask seeds and both directions. Lines: 10th to 90th percentile across splits.}
\label{fig:split}
\end{figure}

Table~\ref{tab:budget} and Figure~\ref{fig:split} give the outcomes when every choice is checked on half B. The clearest failure concerns calibrated re-ranking of the seven positive-trained models. For these models, the weights chosen on Log-Full lose more than twice the budget on half B in \pct{\splitSevCalPosLog} of the \splitCalPosDenseN{} checks (seven models, 100 splits, two directions). Log-Full yields one weight per pair, so these checks test the same seven fixed weights on different halves; in every split direction, \splitCalPosLogModelsMin{} or \splitCalPosLogModelsModal{} of them exceed twice the budget. Of the \splitCalPosDenseN{} calibrated choices made for the same models on the fully observed labels of half A, none exceeds twice the budget. The Log-Full MMR weights for these models exceed twice the budget in only \pct{\splitSevMmrPosLog} of the checks.

Across the held-out checks of all 28 pairs, \pct{\splitSevLog} of the Log-Full choices and \pct{\splitSevLogSmall} of the Log-Small choices lose more than 4\% of NDCG on half B, against \pct{\splitSevDense} of the dense choices. Because the true cost of a weight differs between two groups of about 700 users, \pct{\splitViolDense} of the dense choices still exceed the 2\% budget on half B; their severe excesses come almost entirely from the models trained on all plays, six of which score near the random level (Section~\ref{sec:design-models}).

Severe violations persist when the logs come from the fully observed users themselves. When $\lambda$ is chosen on the logs of half A's own users, \pct{\splitOwnSevCalPos} of the calibrated choices for the positive-trained models exceed twice the budget on half B (bottom row of Figure~\ref{fig:split}), as many as on Log-Full. When it is chosen on the logs of half B, the users on whom it is checked, the share is \pct{\splitOwnSameSevCalPos}. Severe violations thus persist when the same users supply the logs for choosing and the fully observed labels for checking. The two sources still differ in the videos they cover, in the period they were recorded and in how the videos came to be shown, but not in who the users are. Controls for the number of log users and for the catalog leave the violations in place (Appendix~\ref{app:own}).

Over all 28 pairs, the own-log choices often keep $\lambda=0$ (\pct{\splitOwnZero} of the cases). Validation positives outside the fully observed catalog are scarce (median \ownValPosMed{} per user), so two hits in one top-10 list are rare, many weights tie with $\lambda=0$ on ILD-Liked0, and the rule keeps $\lambda=0$. Among the own-log choices that do re-rank, \splitOwnSevNonzeroPct\% exceed twice the budget, against \splitDenseSixSevNonzeroPct\% of the dense choices that re-rank.

On average, dense choices on half A raise ILD-Liked0 on half B by \splitGainDense{} over $\lambda=0$ (right panel of Figure~\ref{fig:split}). The Log-Full choices raise it by only \splitGainLog{}, although they lose more accuracy, partly because they forgo re-ranking on some pairs: for MMR on the models trained on all plays, Log-Full keeps $\lambda=0$ for \pct{\splitZeroMmrAllLog} of the seven pairs, whereas the dense choices keep it in \pct{\splitZeroMmrAllDense} of the checks. Choices on Uniform~1\% of half A exceed the 2\% budget in only \pct{\splitViolUniOne} of the cases, but they keep $\lambda=0$ in \pct{\splitZeroUniOne} and raise ILD-Liked0 by only \splitGainUniOne{} (Section~\ref{sec:budget-zero}).

\subsection{Which pairs fail}
\label{sec:budget-point}

\begin{figure}[t]
\centering
\includegraphics[width=\linewidth]{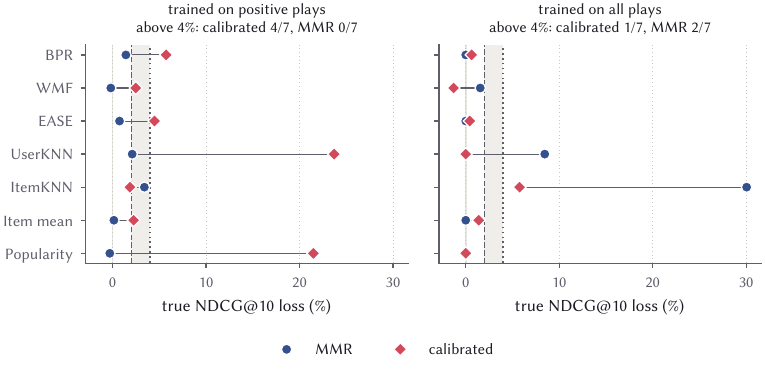}
\Description{Two dot plots, one for models trained on positive plays and one for models trained on all plays. Each row is a model family; a blue circle marks the true NDCG loss of the lambda chosen for MMR and a red diamond the loss for calibrated re-ranking, joined by a thin line. Vertical lines mark 2 and 4 percent. For positive-trained models, calibrated re-ranking exceeds 4 percent for popularity, UserKNN, BPR and EASE, with popularity and UserKNN above 20 percent, while MMR stays below 4 percent. For all-plays models, ItemKNN with MMR loses about 30 percent and UserKNN with MMR about 8 percent.}
\caption{True NDCG@10 loss of the $\lambda$ that rule A chooses on the complete Log-Full validation data with a 2\% budget, for each base model and re-ranker, measured on all 1,411 fully observed users. The loss is relative to $\lambda=0$ of the same base model under full observation, and negative values are gains. Dashed line: budget; dotted line: twice the budget.}
\label{fig:budget}
\end{figure}

Figure~\ref{fig:budget} evaluates the 28 Log-Full weights of the held-out check, which a team would obtain from its complete validation logs, on the fully observed labels of all 1,411 users. Of the 28 pairs, \ptOverTwoLog{} lose more than 2\% of NDCG and \ptOverFourLog{} more than 4\%. The violations concentrate on calibrated re-ranking of the positive-trained models: \ptOverTwoCalPosLog{} of these seven lose more than 2\% and \ptOverFourCalPosLog{} more than 4\%, with a maximum loss of \ptLossMaxCalPosLog\%. With MMR, \ptOverTwoMmrPosLog{} of the same seven models lose more than 2\%, with a maximum loss of \ptLossMaxMmrPosLog\%. Among the models trained on all plays, calibrated re-ranking exceeds the budget only once, since it often raises their true NDCG, whereas MMR loses more than 4\% for \ptOverFourMmrAllLog{} of them, among them ItemKNN with a loss of \ptLossMaxMmrAllLog\%.

\subsection{Why the logs overshoot}
\label{sec:budget-cost}

\begin{figure}[t]
\centering
\includegraphics[width=\linewidth]{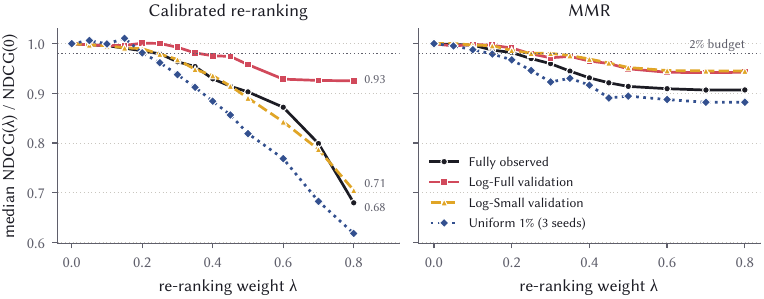}
\Description{Two line charts, calibrated re-ranking and MMR, of the median ratio NDCG(lambda)/NDCG(0) against lambda from 0 to 0.8. For calibration the Log-Full validation curve stays above 0.9 and ends at 0.93, while the fully observed curve falls to 0.68 and the Log-Small curve to 0.71; Uniform 1\% falls slightly below the fully observed curve. For MMR the curves are close.}
\caption{Median cost ratio $\mathrm{NDCG}(\lambda)/\mathrm{NDCG}(0)$ across the 14 base models, on validation data and under full observation (all 1,411 users). Dotted line: 2\% budget of rule A; numbers: calibrated ratios at $\lambda=0.8$.}
\label{fig:cost}
\end{figure}

On Log-Full, the logs understate how much accuracy calibrated re-ranking costs, most consistently for the positive-trained models. Figure~\ref{fig:cost} plots, for each $\lambda$, the median over the 14 base models of the cost ratio $\mathrm{NDCG}(\lambda)/\mathrm{NDCG}(0)$ on validation data and on the fully observed labels of all 1,411 users. At $\lambda=0.8$, the median cost ratio is \costCalTrueBase{} under full observation but \costCalLogBase{} on the Log-Full validation data. Uniform~1\% subsamples show no such understatement (\costCalUniOneBase{}). For MMR the two medians are close (\costMmrLogBase{} on Log-Full, \costMmrTrueBase{} under full observation). For \calibPosLogSmaller{} of the \calibPosN{} non-zero calibrated configurations of the positive-trained models (seven models, 13 weights), Log-Full shows a smaller loss than full observation; over all 14 models, the logs show the larger loss for \calibLogLarger{} of the \calibNonzero{} configurations.

The understatement matters because the rule chooses from the configurations that pass the budget on the validation data. Table~\ref{tab:feasible} counts how many of the 364 non-zero configurations (13 weights for each of the 28 pairs) pass the budget on Log-Full and how many of those lose more than 2\% or 4\% under full observation. Of the \feasPassLog{} passing configurations, \feasOverTwoLog{} exceed the budget in truth and \feasOverFourLog{} exceed it twofold, most of them at larger weights: \feasBigOverFourLog\% of the \feasBigNLog{} passing configurations with $\lambda \ge 0.3$ lose more than 4\% in truth, against \feasSmallOverFourLog\% of the \feasSmallNLog{} with smaller $\lambda$. The set from which the rule chooses thus already contains many weights that break the budget. Whether a choice lands on one of them depends on where the objective peaks; the rule chose the largest passing $\lambda$ in only \feasSelIsMaxLog{} of its \feasSelNonzeroLog{} non-zero choices. For MMR on the all-plays models, \feasOverFourMmrAllLog{} of the \feasPassMmrAllLog{} passing configurations lose more than 4\%, but the rule re-ranks only \feasSelNonzeroMmrAllLog{} of the seven pairs (\feasSelOverFourMmrAllLog{} of them severely). For calibrated re-ranking of the positive-trained models, a smaller share of the passing configurations lose more than 4\% (Table~\ref{tab:feasible}), but the rule picks one of them for \ptOverFourCalPosLog{} of the seven pairs.

\begin{table}[t]
\caption{Non-zero configurations ($\lambda>0$) that pass the 2\% budget on the validation data, and their true NDCG loss. The last column counts selected weights: pairs whose chosen $\lambda$ loses more than 4\% in truth on all 1,411 users, out of 7 pairs per group (28 in total). Each group of seven base models has 91 non-zero configurations (13 weights each); the last row pools the groups.}
\label{tab:feasible}
\footnotesize
\setlength{\tabcolsep}{4pt}
\begin{tabular}{@{}l l *{5}{c}@{}}
\toprule
\input{generated/tab_feasible.tex} 
\bottomrule
\end{tabular}
\end{table}

Under full observation, calibrated re-ranking loses more NDCG the more it raises the mean duration of the listed videos. For the positive-trained models, the true cost ratio and the change in mean duration have a Spearman correlation of \durCostRhoCalPos{} across the \durCostNCalPos{} configurations of the ranking analysis (seven models, four values of $\lambda$); at $\lambda=0.8$ the mean duration of the listed videos rises by \durLongerCalPosPct\% (median over the seven models), and the median cost ratio is \costCalPosTrueTop{}. Since the label strongly favours short videos under full observation (Section~\ref{sec:data-kuairec}), replacing short videos with longer ones costs hits. On the Log-Full validation lists, the same re-ranking raises the mean duration less (by \fineDurLongerCalPosLogPct\% at $\lambda=0.8$, against \fineDurLongerCalPosTruthPct\% under full observation), and the cost follows the change in duration more loosely (Spearman \fineDurRhoCalPosLog{} against \fineDurRhoCalPosTruth{}, over the 13-weight grid). Over the same grid, the understatement (the cost ratio on Log-Full minus that under full observation) is largest where re-ranking raises the duration of the fully observed lists most (Spearman \fineUnderDurRhoCalPos{}). Larger weights raise both the duration and the loss, so these correlations cannot isolate duration as the cause. Section~\ref{sec:sens-duration} therefore removes most of the label's dependence on duration: the median understatement shrinks, but the violations remain.

On the 7,401 videos covered by the fully observed users' own logs, calibrated re-ranking even appears to improve NDCG. For the positive-trained models at $\lambda=0.8$, the median cost ratio is \fineCostCalPosOwn{} on these users' own logs and \fineCostCalPosNt{} on the other users' logs restricted to the same videos (Log-NT in Appendix~\ref{app:own}); on the fully observed catalog it is \fineCostCalPosTruth{}. Exposure that follows the user's history may contribute. For each user we divided the average weight that the training history gives to the categories of a set of videos by the same average over the user's candidate videos. This ratio is \alignOwnPos{} for the fully observed users' logged positives and \alignTruthPos{} for their positives under full observation; paired over users, the logged positives are \alignPairPct\% more concentrated in the history's categories (Appendix~\ref{app:own}). The difference is modest, but it means that the logged positives lie closer to the target that calibrated re-ranking pulls toward.

Agreement in the median does not protect the choices. On Log-Small the median cost ratio of calibrated re-ranking at $\lambda=0.8$ is \costCalLogSmallBase{}, close to the truth, yet over all 28 pairs \pct{\splitSevLogSmall} of its choices exceed twice the budget on held-out users. When $\lambda$ is chosen and checked under the duration-adjusted label of Section~\ref{sec:sens-duration}, the median ratios move from \costCalLogBase{} on the logs and \costCalTrueBase{} in truth to \costCalLogDur{} and \costCalTrueDur{}, but the share of severe Log-Full choices falls only from \pct{\splitSevLog} to \pct{\durSplitSevLog}. Similar medians can still leave the wrong weights admissible for individual pairs, and the rule picks among exactly those weights.

\subsection{Uniform subsamples: noisy cost estimates}
\label{sec:budget-zero}

Uniform subsamples do not understate the cost in the median (Figure~\ref{fig:cost}), but at 1\% density they measure the cost of a single configuration with much noise: for \pct{\flipNdcgUniOne} of the 112 re-ranked configurations they get even the direction of the change in NDCG relative to $\lambda=0$ wrong (Section~\ref{sec:agree-flips}). Noisy costs can make the wrong weights admissible, and sparse hits can make the objective tie.

Under rule A the second step usually decides nothing, because ILD-Liked0 is zero for any user whose top-10 list contains fewer than two known positives. At Uniform~1\%, users rarely have two known positives in the same top-10 list. In the median configuration, \dblShareMedUniOne\% of the users with at least one known positive candidate have two hits in their list, against \dblShareMedTruth\% under full observation, and about half of the configurations have no such user at all. When the rule is applied once to each pair and mask on all 1,411 users (Appendix~\ref{app:rq2}), it keeps $\lambda=0$ in \ptZeroUniOne{} of \ptNUniOne{} decisions, \zeroTieUniOne{} of them because an admissible non-zero $\lambda$ ties with $\lambda=0$ and the tie goes to the smaller weight. Choosing $\lambda=0$ incurs no re-ranking loss, so on held-out users only \pct{\splitSevUniOne} of the Uniform~1\% choices exceed twice the budget, but their mean gain in ILD-Liked0 is only \splitGainUniOne{}.

With Ser-Pop, a single hit can distinguish weights, so under rule B the objective varies with $\lambda$ on sparse data and the rule is no longer held at $\lambda=0$. On held-out users, the choices on Uniform~1\% of half A keep $\lambda=0$ in \pct{\hoBZeroUniOne} of the cases and exceed twice the budget in \pct{\hoBSevUniOne}, against \pct{\hoBSevDense} for the dense choices. Their errors go both ways: the chosen $\lambda$ is larger than $\lambda^*$, the weight rule B selects on half B's fully observed labels, in \pct{\hoBAboveUniOne} of the cases and smaller in \pct{\hoBBelowUniOne}, and the mean true NDCG loss is \hoBLossUniOne\%, a small gain. On Log-Full the errors lean to one side: the chosen $\lambda$ is larger than $\lambda^*$ in \pct{\hoBAboveLog} of the cases, \pct{\hoBSevLog} of the choices exceed twice the budget, and the mean true loss is \hoBLossLog\%, more than under rule A (Table~\ref{tab:heldout-more} in Appendix~\ref{app:rq2}).

\subsection{Regret and other budgets}
\label{sec:budget-other}

Regret alone would have hidden the violations. Regret uses only the objective, and a choice that exceeds the budget can come close to the objective value of $\lambda^*$ or surpass it. On held-out users, the median regret of the Log-Full choices is \hoRegretLog\%, smaller than the \hoRegretUniOne\% of the Uniform~1\% choices, although \pct{\splitSevLog} of the Log-Full choices exceed twice the budget against \pct{\splitSevUniOne} of the Uniform~1\% choices.

The ordering of Log-Full and dense choices holds for the other budgets (Appendix~\ref{app:rq2}). With a 1\% budget, \pct{\splitSevLogTolOne} of the Log-Full choices and \pct{\splitSevDenseTolOne} of the dense choices exceed twice the budget on held-out users; with 5\%, the shares are \pct{\splitSevLogTolFive} and \pct{\splitSevDenseTolFive}. The originally planned objective, ILD-Liked (rule A2), was examined only in the bootstrap check on all 1,411 users. On Uniform~1\% it never reaches the 30-user threshold, so no choice can be made; on Log-Full, \pct{\rqsevLogRuleAtwo} of the resampled choices that can be made exceed the budget severely.

%% file: generated/tab_budget.tex
Setting & $\lambda{=}0$ & Loss ${>}2\%$ & Loss ${>}4\%$ & \makecell{Loss ${>}4\%$,\\ pos.\ calib.} & NDCG loss (\%) & ILD-Lk0 gain \\
\midrule
Dense, half A & 0.12 & 0.20 & 0.05 & 0.00 & $-$2.5 & 0.021 \\
Uniform 16\%, half A & 0.40 & 0.14 & 0.07 & 0.00 & $-$0.7 & 0.012 \\
Uniform 1\%, half A & 0.93 & 0.04 & 0.02 & 0.03 & +0.2 & 0.003 \\
Pop 1\%, half A & 0.89 & 0.06 & 0.03 & 0.05 & +0.3 & 0.004 \\
Pos 1\%, half A & 0.70 & 0.02 & 0.01 & 0.00 & +0.2 & 0.006 \\
\midrule
Log-Small & 0.14 & 0.28 & 0.17 & 0.24 & +2.4 & 0.014 \\
Log-Full & 0.21 & 0.38 & 0.23 & 0.56 & +4.1 & 0.013 \\
Own logs, half A & 0.65 & 0.25 & 0.21 & 0.55 & +4.1 & 0.007 \\

%% file: generated/tab_feasible.tex
Validation & Pairs & Non-zero & Pass budget & \ldots{} ${>}2\%$ in truth & \ldots{} ${>}4\%$ in truth & Chosen, ${>}4\%$ \\
\midrule
Log-Full & positive-trained, calibrated & 91 & 49 & 22 & 14 & 4/7 \\
 & positive-trained, MMR & 91 & 38 & 12 & 4 & 0/7 \\
 & all-plays, calibrated & 91 & 47 & 12 & 9 & 1/7 \\
 & all-plays, MMR & 91 & 33 & 27 & 26 & 2/7 \\
 & \emph{all pairs} & 364 & 167 & 73 & 53 & 7/28 \\
\midrule
Log-Small & positive-trained, calibrated & 91 & 33 & 7 & 5 & 2/7 \\
 & positive-trained, MMR & 91 & 47 & 19 & 9 & 0/7 \\
 & all-plays, calibrated & 91 & 37 & 7 & 3 & 1/7 \\
 & all-plays, MMR & 91 & 43 & 32 & 27 & 2/7 \\
 & \emph{all pairs} & 364 & 160 & 65 & 44 & 5/28 \\

%% file: sections/agreement.tex
\section{Ranking Models and Judging Re-ranking Effects}
\label{sec:agree}

\begin{figure}[t]
\centering
\includegraphics[width=\linewidth]{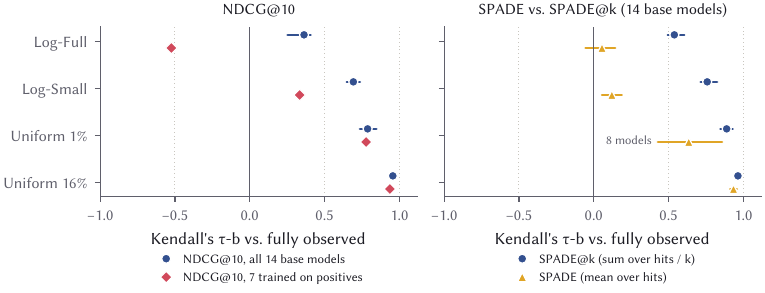}
\Description{Two dot-plot panels with four rows: Log-Full, Log-Small, Uniform 1\% and Uniform 16\%. Left panel, NDCG@10: Kendall's tau for all 14 base models is about 0.36, 0.69, 0.79 and 0.96; for the seven positive-trained models it is about -0.52, 0.33, 0.78 and 0.94. Right panel: SPADE@k agrees at about 0.54, 0.76, 0.89 and 0.96, whereas SPADE agrees at about 0.05, 0.12, 0.63 (only eight models defined) and 0.93.}
\caption{Agreement between sparse and fully observed rankings of the base models (Kendall's $\tau_b$), full candidate set, relevance threshold 2. Left: NDCG@10 for all 14 base models and for the seven trained on positive plays. Right: SPADE, which averages over the hits, and SPADE@k, which sums over them and divides by $k$. Log settings show 95\% bootstrap intervals over users; Uniform settings show the mean and range over three seeds.}
\label{fig:scope}
\end{figure}

This section turns to RQ2: how well sparse data rank the 14 base models, and whether they get right the direction in which a re-ranker moves each metric relative to $\lambda=0$. Table~\ref{tab:rq1} and Figure~\ref{fig:scope} give the ranking agreement. Sections~\ref{sec:agree-subsampled}--\ref{sec:agree-spade} use full candidates, and Section~\ref{sec:agree-candidates} turns to the other candidate sets.

\begin{table}[t]
\caption{Kendall's $\tau$ between sparse and fully observed rankings of the 14 base models, full candidate set. Subsampled settings: mean over three seeds. $^{*}$: at least one model dropped because fewer than 30 users had a defined value. List-only metrics agree perfectly in the subsampled settings by construction. Intervals are in Appendix~\ref{app:rq1}.}
\label{tab:rq1}
\footnotesize
\setlength{\tabcolsep}{2.8pt}
\begin{tabular}{@{}l *{12}{c}@{}}
\toprule
& \multicolumn{8}{c}{Uses labels} & \multicolumn{4}{c}{List-only} \\
\cmidrule(lr){2-9}\cmidrule(l){10-13}
\input{generated/tab_rq1_main.tex} 
\bottomrule
\end{tabular}
\end{table}

\subsection{Uniform subsamples largely preserve the ranking of models}
\label{sec:agree-subsampled}

When the observed cells are a uniform random sample of the fully observed matrix, the sparse NDCG ranking of the base models stays close to the fully observed one. With 1\% of the cells observed, about one and a half known positives per user on average over all 1,411 users, NDCG ranks the 14 base models with $\tau=$~\tauNdcgUniOne{}; at 16\% the agreement reaches \tauNdcgUniSixteen{}, close to the \ceilNdcgMain{} between two fully observed halves of the users. Weighting the sample toward videos with many training plays (Pop) or many training positive plays (Pos) does not lower the agreement at 1\% (Table~\ref{tab:rq1}).

Most feedback-based beyond-accuracy metrics hold up almost as well. For those that keep all 14 models, agreement at Uniform~1\% ranges from \tauLikedZeroUniOne{} (ILD-Liked0) to \tauSerUniOne{} (Ser-Pop). The two metrics that average over hits do worse. SPADE loses some models to the 30-user threshold at 1\% and 5\% (Table~\ref{tab:rq1}). ILD-Liked, which needs two hits in a list, misses the threshold for most models at 1\% and 5\%, and even at 16\% it agrees at only 0.57 over the models that remain (Table~\ref{tab:ci-full}); its reference ranking is itself unstable, with an agreement of only \ceilLikedMain{} between two fully observed halves.

Wide gaps in NDCG help explain the high agreement: the base models range from near the random level to \ndcgItemMeanAll{} (Section~\ref{sec:design-models}), far more than the noise of a 1\% sample. Among the seven positive-trained models, whose differences are smaller, agreement at Uniform~1\% is still \posSevenUniOneBase{}, although ordering strong models is known to be harder~\cite{pereira2026sampling}. The gaps go together with video length. Across the 14 base models, NDCG under full observation and the mean duration of the videos in a model's lists have a Spearman correlation of \durListRhoTruth{}, and under the duration-adjusted label agreement at Uniform~1\% falls to \onebUniOneDur{} (Section~\ref{sec:sens-duration}).

\subsection{Platform logs agree less}
\label{sec:agree-logs}

On the platform logs, NDCG agreement is lower. Log-Full ranks the base models with $\tau=$~\tauNdcgLog{}, and Log-Small, which restricts the same users to the fully observed videos, with \tauNdcgLogSmall{}. Both are below Uniform~1\%, although a log user has many more known positives than a user in a 1\% sample (Section~\ref{sec:data}).

The overall $\tau$ hides a reversal within the seven positive-trained models. Log-Full largely reverses their fully observed order ($\tau=$~\posSevenLogBase{}), while Log-Small keeps part of it (\posSevenLogSmallBase{}). Under full observation the best two of the seven are the two non-personalized models, item mean and popularity; on Log-Full they are the worst two.

The overall agreement is still positive because most pairs of models with different training inputs keep their order. On Log-Full every positive-trained model scores above every all-plays model. Under full observation the same holds with one exception: the all-plays item-mean model ranks second of all 14, just behind its positive-trained counterpart (both reach an NDCG of \ndcgItemMeanPos{}). Of the 49 pairs that cross the two groups, Log-Full therefore reverses only the six that set the all-plays item-mean model against the positive-trained models it beats under full observation. These correctly ordered pairs outweigh the reversed pairs within the positive-trained group (Figure~\ref{fig:threshold}, left, in Section~\ref{sec:sens-threshold}).

Parajuli et al.~\cite{parajuli2026convergent} found negative agreement on KuaiRec. Using their random hold-out of five interactions per user on all 7,176 users of the large matrix, with the models retrained, we also obtain negative agreement ($\tau=$~\tauSoneE{}, against their $-0.25$; Appendix~\ref{app:rq1}).

Beyond-accuracy metrics also agree less on the logs than under uniform sampling (Table~\ref{tab:rq1}). SPADE hardly agrees at all (Section~\ref{sec:agree-spade}), and among the positive-trained models Ser-Pop is reversed as well ($\tau=$~\posSevenSerLogBase{}). The list-only metrics use no labels, yet on Log-Full ILD agrees at only \tauIldLog{} and novelty not at all (\tauNovLog{}), with similar values on Log-Small, which uses the reference catalog. Their lists differ because they are produced for other users, and because the videos a user has already watched are removed from the candidates: on average \driftSeenShare\% of the fully observed videos for a log user, whereas the reference ranks all 3,327 videos for every fully observed user.

\subsection{Sparse data often misjudge the direction of a re-ranker's effect}
\label{sec:agree-flips}

Choosing $\lambda$ depends on much smaller differences than ranking models: the change that a re-ranker causes in one model's metrics. For each of the 112 re-ranked configurations (Section~\ref{sec:design-agreement}), we compare the change relative to the same base model at $\lambda=0$ under sparse and under full observation, and count a flip when the two changes have opposite signs. The three seeds of a subsampled setting are pooled, and comparisons in which either change is zero or undefined are left out; for NDCG this removes almost none. Table~\ref{tab:flips} gives the share of flips among the remaining comparisons. For NDCG it is \pct{\flipNdcgLogFull} on Log-Full, \pct{\flipNdcgLogSmall} on Log-Small and \pct{\flipNdcgUniOne} at Uniform~1\%, the setting that ranks the base models well.

\begin{table}[t]
\caption{Share of re-ranked configurations whose change relative to the same base model at $\lambda=0$ has the opposite sign under sparse and full observation (full candidate set; subsampled settings pooled over three seeds; configurations with a zero or undefined change on either side are left out). Not shown: Recall, which behaves like NDCG; ILD and Mis-Train, which the re-rankers change by design and which flip in at most 3\% of configurations; SPADE and ILD-Liked, which are undefined for many configurations.}
\label{tab:flips}
\footnotesize
\setlength{\tabcolsep}{4pt}
\begin{tabular}{@{}l *{8}{c}@{}}
\toprule
\input{generated/tab_flips.tex} 
\bottomrule
\end{tabular}
\end{table}

Under Uniform~1\%, the flips concentrate on configurations whose true change in NDCG is small; among the quarter with the largest true change relative to the base model's NDCG, few flip. On Log-Full the largest changes flip about as often as the smallest, and most flips are true losses that the logs show as gains, above all for the positive-trained models. This is the understated cost of Section~\ref{sec:budget-cost}, seen configuration by configuration. A flip shows only that the direction is wrong; whether a budget is misjudged also depends on the size of the change.

ILD-Liked0, the objective of rule A, flips in most comparisons at 1\% density. One way this happens is when a re-ranker pushes one of a list's two observed hits out: the list's value drops to zero, even if under full observation the same re-ranker makes the liked items in the list more diverse.

\subsection{SPADE tracks the popularity of the hits on the logs}
\label{sec:agree-spade}

On the logs, SPADE ranks the base models far less consistently with full observation than SPADE@k does: $\tau=$~\sensSpadeLogBase{} against \tauSpadeKLog{} on Log-Full, and \spadeTauLogSmall{} against \tauSpadeKLogSmall{} on Log-Small. The two use the same value per hit. For a list with hits, SPADE@k equals the mean value of the hits times the share of the $k$ positions that are hits, whereas SPADE takes the mean value alone and leaves out users without hits.

On the logs, high scores go with low training popularity. On Log-Small, a model's mean SPADE and the training popularity of its hits have a Spearman correlation of \spadeHitpopRhoLog{} across models, against \spadeHitpopRhoTruth{} under full observation. Many logged positives fall on videos that were unpopular during training and gained plays later (Appendix~\ref{app:spade}): their mean training-popularity percentile among the fully observed videos is \driftPctLog{}, against \driftPctTruth{} for the positives under full observation. Models that recommend such videos collect hits with high SPADE values.

\subsection{Candidate sets}
\label{sec:agree-candidates}

Restricting the candidate set changes how the base models are ranked (Tables~\ref{tab:ci-test} and~\ref{tab:ci-neg} in Appendix~\ref{app:rq1}). In the subsampled settings it breaks the perfect agreement of the list-only metrics, because the sampled candidates change which items reach the lists: at Uniform~1\%, ILD agrees at only \tauIldUniOneTest{} when only the sampled test items are ranked. On the logs it raises the NDCG agreement. Ranking only the videos a user played in the test period raises NDCG agreement on Log-Full from \tauNdcgLog{} to \tauNdcgLogTest{}, and the 1+100 set raises it to \tauNdcgLogNeg{}; on Log-Small agreement stays near its full-candidate value (\tauNdcgLogSmallTest{} and \tauNdcgLogSmallNeg{}). All of these are compared with the reference ranking over full candidates. When only played videos are ranked, a model gains nothing from ranking played videos above unplayed ones.

%% file: generated/tab_rq1_main.tex
Setting & NDCG & Recall & Ser-Pop & SPADE & SPADE@k & ILD-Lk0 & ILD-Rel & Mis-Test & ILD & Nov. & Mis-Train & Cov. \\
\midrule
Log-Full & 0.36 & 0.41 & 0.52 & 0.05 & 0.54 & 0.41 & 0.30 & 0.63 & 0.29 & $-$0.01 & 0.60 & 0.58 \\
Log-Small & 0.69 & 0.71 & 0.85 & 0.12 & 0.76 & 0.58 & 0.71 & 0.58 & 0.27 & 0.01 & 0.60 & 0.60 \\
\midrule
Uniform 1\% & 0.79 & 0.87 & 0.90 & 0.63$^{*}$ & 0.89 & 0.69 & 0.71 & 0.77 & 1.00 & 1.00 & 1.00 & 1.00 \\
Uniform 5\% & 0.90 & 0.89 & 0.94 & 0.83$^{*}$ & 0.95 & 0.77 & 0.80 & 0.86 & 1.00 & 1.00 & 1.00 & 1.00 \\
Uniform 16\% & 0.96 & 0.96 & 0.96 & 0.93 & 0.96 & 0.79 & 0.88 & 0.97 & 1.00 & 1.00 & 1.00 & 1.00 \\
Pop 1\% & 0.87 & 0.87 & 0.93 & 0.61$^{*}$ & 0.87 & 0.73 & 0.74 & 0.79 & 1.00 & 1.00 & 1.00 & 1.00 \\
Pop 16\% & 0.88 & 0.90 & 0.92 & 0.84 & 0.88 & 0.87 & 0.89 & 0.97 & 1.00 & 1.00 & 1.00 & 1.00 \\
Pos 1\% & 0.90 & 0.90 & 0.94 & 0.89$^{*}$ & 0.83 & 0.76 & 0.85 & 0.76 & 1.00 & 1.00 & 1.00 & 1.00 \\
Pos 16\% & 0.91 & 0.88 & 0.95 & 0.81 & 0.87 & 0.91 & 0.93 & 0.79 & 1.00 & 1.00 & 1.00 & 1.00 \\

%% file: generated/tab_flips.tex
Setting & NDCG & Ser-Pop & ILD-Lk0 & ILD-Rel & Mis-Test & SPADE@k & Nov. & Cov. \\
\midrule
Log-Full & 0.55 & 0.64 & 0.30 & 0.52 & 0.04 & 0.56 & 0.28 & 0.18 \\
Log-Small & 0.34 & 0.42 & 0.38 & 0.37 & 0.04 & 0.49 & 0.32 & 0.16 \\
\midrule
Uniform 1\% & 0.28 & 0.26 & 0.67 & 0.35 & 0.00 & 0.30 & 0.00 & 0.00 \\
Uniform 5\% & 0.21 & 0.16 & 0.64 & 0.26 & 0.00 & 0.21 & 0.00 & 0.00 \\
Uniform 16\% & 0.12 & 0.13 & 0.54 & 0.25 & 0.00 & 0.17 & 0.00 & 0.00 \\
Pop 1\% & 0.25 & 0.23 & 0.61 & 0.37 & 0.00 & 0.35 & 0.00 & 0.00 \\
Pop 16\% & 0.21 & 0.17 & 0.56 & 0.28 & 0.00 & 0.26 & 0.00 & 0.00 \\
Pos 1\% & 0.23 & 0.17 & 0.69 & 0.22 & 0.00 & 0.28 & 0.00 & 0.00 \\
Pos 16\% & 0.10 & 0.12 & 0.17 & 0.18 & 0.00 & 0.18 & 0.00 & 0.00 \\

%% file: sections/sensitivity.tex
\section{Robustness}
\label{sec:sens}

Table~\ref{tab:sensitivity} repeats the budget checks, the cost ratios at a fixed $\lambda$ and the ranking agreement of selected metrics under the variants of Section~\ref{sec:design-variants}: relevance thresholds of 1 and 3, lists of length 20, finer categories and a duration-adjusted label, with every choice of $\lambda$ checked on held-out users. In every column, between \pct{\hoMinSevLogAll} and \pct{\hoMaxSevLogAll} of the Log-Full choices exceed twice the budget, at least \hoMinDiffSevAll{} percentage points more than the dense choices on half A. The NDCG ranking of the base models also keeps the order of the settings: Log-Full agrees least with full observation, Log-Small more and the subsampled settings most. What changes is the size of the effects. On Log-Full, NDCG agreement turns negative at the lower threshold and under the duration-adjusted label, and under that label Ser-Pop agreement falls from \sensSerLogBase{} to \sensSerLogDur{}.

\begin{table}[t]
\caption{Main quantities under each variant. Main: watch ratio above 2, $k=10$, 31 coarse categories. Dur.: duration-adjusted label (Section~\ref{sec:sens-duration}). Upper block: rule A with a 2\% budget, choices checked on held-out half B as in Table~\ref{tab:budget} (mean over 100 splits); ``severe'' means a true NDCG loss above twice the budget; ``max severe, subsampled'' is the largest share among the subsampled settings on half A; ``pos.\ calib.'' is calibrated re-ranking of the seven positive-trained models; cost ratios are medians over base models of $\mathrm{NDCG}(0.8)/\mathrm{NDCG}(0)$ on the complete validation data and under full observation. Lower block: Kendall's $\tau$ over the 14 base models, full candidate set; subsampled settings averaged over three seeds. $^{*}$ as in Table~\ref{tab:rq1}.}
\label{tab:sensitivity}
\footnotesize
\setlength{\tabcolsep}{4pt}
\begin{tabular}{@{}l *{6}{c}@{}}
\toprule
\input{generated/tab_sensitivity.tex} 
\bottomrule
\end{tabular}
\end{table}

\subsection{Relevance threshold}
\label{sec:sens-threshold}

Raising the threshold to a watch ratio of 3 changes NDCG agreement little (\tauNdcgLogThrThree{} on Log-Full, \sensSimMinThrThree{} to \sensSimMaxThrThree{} in the subsampled settings), but the rarer positives hurt ILD-Liked0: at Uniform~1\% it agrees at only \sensLikedZeroUniOneThrThree{}, and rule A keeps $\lambda=0$ in \pct{\hoZeroUniOneThrThree} of the choices.

At a threshold of 1, Log-Full ranks the base models by NDCG with $\tau=$~\tauNdcgLogThrOne{}, while Log-Small (\tauNdcgLogSmallThrOne{}) and the subsampled settings (\sensSimMinThrOne{} to \sensSimMaxThrOne{}) change little. At this threshold \logPosShareOne\% of the log users' test-period plays count as positive, against \logPosShareTwo\% at 2. With so many positives, a model that predicts which videos a user will play, including those the platform chose to show, can score well on the logs, and the all-plays models are trained to do exactly that.

\begin{figure}[t]
\centering
\includegraphics[width=\linewidth]{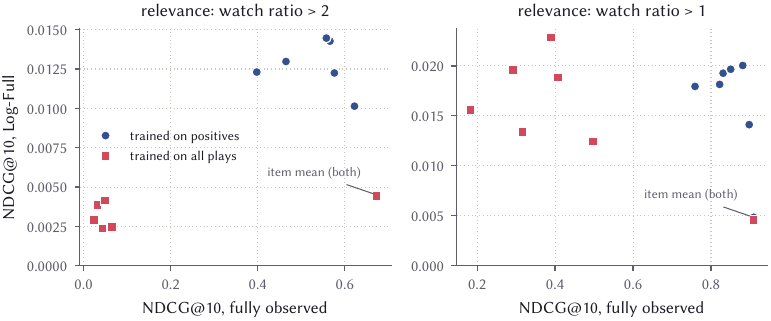}
\Description{Two scatter plots of per-model NDCG@10 on Log-Full against NDCG@10 under full observation, at relevance thresholds 2 and 1. At threshold 2 the positive-trained models are clearly above the all-plays models on both axes, except the item-mean models, which are best under full observation and low on the log; at threshold 1 the two groups overlap on the log axis.}
\caption{NDCG@10 of the 14 base models on Log-Full (vertical axis) and under full observation (horizontal axis), at relevance thresholds 2 (left) and 1 (right). Blue circles: models trained on positive plays; red squares: models trained on all plays. Full candidate set.}
\label{fig:threshold}
\end{figure}

Figure~\ref{fig:threshold} shows this model by model. Under full observation the positive-trained models stay clearly ahead at either threshold, except in the item-mean family; in each other family, the all-plays model reaches at most \famRatioTrueMaxThrOne{} of its counterpart's NDCG even at threshold 1. On Log-Full the same ratio for these six families is \famRatioLogMinBase{} to \famRatioLogMaxBase{} at threshold 2, so the groups stay apart, but \famRatioLogMinThrOne{} to \famRatioLogMaxThrOne{} at threshold 1, where they overlap. With the groups overlapping, the pairs across them no longer sustain a positive overall agreement, and within each group the logs disagree with full observation: agreement is \posSevenLogThrOne{} within the positive-trained models and \allSevenLogThrOne{} within the all-plays models, and the two item-mean models, the best under full observation, score lowest of all on Log-Full. Ranking only the videos each user played raises the NDCG agreement of Log-Full from \tauNdcgLogThrOne{} to \tauNdcgLogTestThrOne{}, against the fully observed ranking at the same threshold.

For the choice of $\lambda$, more positives mean more lists with two hits, so ILD-Liked0 separates the weights more often, and at Uniform~1\% the rule keeps $\lambda=0$ less often (\pct{\hoZeroUniOneThrOne} of the choices, against \pct{\hoZeroUniOneBase} at threshold 2). The Log-Full choices become more harmful: \pct{\hoViolLogThrOne} exceed the budget on held-out users, and \pct{\hoSevLogThrOne} exceed it twofold, against \pct{\hoSevDenseThrOne} of the dense choices.

\subsection{A duration-adjusted relevance label}
\label{sec:sens-duration}

Under the main label, relevance depends strongly on video length (Section~\ref{sec:data-kuairec}), and the models' NDCG follows the duration of the videos they recommend (Section~\ref{sec:agree-subsampled}). Such a label could favour models that recommend short videos whatever users prefer, so we tried a label that weakens the dependence. Videos are split into ten bins at the deciles of the durations of the videos in the training segment. Each bin receives its own watch-ratio threshold, chosen so that the bin's positive rate among training-segment plays equals the training segment's overall rate under the main label (7.7\%). The same thresholds are applied to the logs and to the fully observed matrix, and the models are not retrained. These bins are cut at the deciles of the training catalog, not of the fully observed videos as in Section~\ref{sec:data-kuairec}, and the shortest holds only \durShortBinShareTruth\% of the fully observed interactions. In the fully observed matrix, the shortest and the longest bin have \durShortTruthMain\% and \durLongTruthMain\% positives under the main label, and \durShortTruthDur\% and \durLongTruthDur\% under the adjusted label.

For the choice of $\lambda$, the adjusted label narrows the gap between the median costs on the logs and under full observation but leaves most of the violations (Section~\ref{sec:budget-cost}). They remain concentrated on calibrated re-ranking of the positive-trained models, where \pct{\durSplitSevCalPosLog} of the Log-Full choices exceed twice the budget, against \pct{\durSplitSevCalPosDense} of the dense choices. Over all pairs, the Log-Full share of severe violations exceeds the dense share in every split, by \durSplitDiffSevLog{} percentage points on average.

In the subsampled settings, the label lowers NDCG agreement somewhat (\onebUniOneDur{} at Uniform~1\%, \durTauUniSixteen{} at Uniform~16\%). It also narrows the true differences between models, and the agreement between two fully observed halves falls from \ceilNdcgMain{} to \ceilNdcgDur{}. On the logs it lowers agreement much more, from \tauNdcgLog{} to \onebLogDur{} on Log-Full and from \tauNdcgLogSmall{} to \onebLogSmallDur{} on Log-Small. With the same thresholds, the longest bin has \durLongLogDur\% positives in the log test segment, close to the \durShortLogDur\% of the shortest, but only \durLongTruthDur\% under full observation. The adjusted rates are thus close across durations in the log test segment but not under full observation, which fits the selective exposure suggested in Section~\ref{sec:data-kuairec}. A label calibrated on the logs inherits the platform's exposure process: it corrects the duration effect within the population the platform chose to show each video to, not in the population of all users. Configurations that recommend longer videos accordingly rank better on Log-Full than under full observation. Across the 126 configurations, the mean duration of a configuration's lists and its rank difference (rank on Log-Full minus fully observed rank, with rank 1 the best) have a Spearman correlation of \durRhoLogDur{}. The correlation is \durRhoLogMain{} under the main label and between \durRhoSimMin{} and \durRhoSimMax{} in the subsampled settings.

\subsection{List length and category granularity}
\label{sec:sens-k-cat}

With lists of length 20, NDCG agreement differs from the main analysis by at most \kTwentyMaxDiff{} in any setting, and \pct{\hoSevLogKTwenty} of the Log-Full choices exceed twice the budget on held-out users, against \pct{\hoSevDenseKTwenty} of the dense choices. With the finer categories, calibrated re-ranking costs less under full observation: at $\lambda=0.8$ it keeps \costCalTrueFine{} of the NDCG at $\lambda=0$, against \costCalTrueBase{} with the coarse categories. Yet at Uniform~1\% rule A still keeps $\lambda=0$ in \pct{\hoZeroUniOneFine} of the choices, and \pct{\hoSevLogFine} of the Log-Full choices exceed twice the budget, against \pct{\hoSevDenseFine} of the dense choices. Log-Small is the exception: its severe-violation share falls from \pct{\hoSevLogSmallBase} to \pct{\hoSevLogSmallFine}.

%% file: generated/tab_sensitivity.tex
Quantity & Main & $>1$ & $>3$ & $k=20$ & Fine cat. & Dur. \\
\midrule
\multicolumn{7}{l}{\emph{Choosing $\lambda$: rule A, 2\% budget, checked on held-out half B (mean over 100 splits)}} \\
Violated, Log-Full & 0.38 & 0.51 & 0.34 & 0.51 & 0.32 & 0.31 \\
Severe, Log-Full & 0.23 & 0.48 & 0.23 & 0.45 & 0.25 & 0.21 \\
Severe, Log-Small & 0.17 & 0.21 & 0.25 & 0.23 & 0.07 & 0.17 \\
Severe, Dense half A & 0.05 & 0.01 & 0.09 & 0.04 & 0.03 & 0.08 \\
Max severe, subsampled half A & 0.10 & 0.10 & 0.07 & 0.10 & 0.03 & 0.09 \\
Severe, pos.\ calib.: Log-Full & 0.56 & 0.86 & 0.14 & 0.97 & 0.43 & 0.37 \\
\quad Dense half A & 0.00 & 0.00 & 0.02 & 0.00 & 0.00 & 0.04 \\
$\lambda{=}0$, Uniform 1\%, half A & 0.93 & 0.65 & 0.99 & 0.84 & 0.91 & 0.97 \\
Cost ratio, calib.\ $\lambda{=}0.8$: Log-Full val. & 0.93 & 1.06 & 0.80 & 0.95 & 0.98 & 0.90 \\
\quad fully observed & 0.68 & 0.88 & 0.64 & 0.79 & 0.89 & 0.81 \\
Cost ratio, MMR $\lambda{=}0.8$: Log-Full val. & 0.94 & 0.95 & 0.94 & 0.88 & 0.98 & 0.93 \\
\quad fully observed & 0.91 & 0.95 & 0.89 & 0.83 & 0.99 & 0.95 \\
\midrule
\multicolumn{7}{l}{\emph{Ranking agreement: Kendall's $\tau$ (14 base models, full candidates)}} \\
NDCG, Log-Full & 0.36 & $-$0.14 & 0.47 & 0.36 & 0.36 & $-$0.14 \\
NDCG, Log-Small & 0.69 & 0.67 & 0.74 & 0.71 & 0.69 & 0.45 \\
NDCG, Uniform 1\% & 0.79 & 0.86 & 0.77 & 0.85 & 0.79 & 0.75 \\
NDCG, Uniform 16\% & 0.96 & 0.94 & 0.92 & 0.94 & 0.96 & 0.84 \\
NDCG, Pop 1\% & 0.87 & 0.77 & 0.85 & 0.87 & 0.87 & 0.78 \\
NDCG, Pop 16\% & 0.88 & 0.75 & 0.86 & 0.90 & 0.88 & 0.82 \\
NDCG, Pos 1\% & 0.90 & 0.89 & 0.89 & 0.90 & 0.90 & 0.81 \\
Ser-Pop, Log-Full & 0.52 & 0.23 & 0.60 & 0.60 & 0.52 & $-$0.01 \\
SPADE, Log-Full & 0.05 & $-$0.08 & 0.01 & 0.25 & 0.05 & 0.10 \\
ILD-Lk0, Uniform 1\% & 0.69 & 0.60 & 0.21 & 0.72 & 0.71 & 0.31 \\
ILD, Log-Full & 0.29 & 0.29 & 0.29 & 0.32 & 0.18 & 0.29 \\

%% file: sections/discussion.tex
\section{Discussion}
\label{sec:discussion}

\subsection{Why the choice of \texorpdfstring{$\lambda$}{lambda} goes wrong}
\label{sec:disc-two}

Both failures of Section~\ref{sec:budget} involve two steps of the rule: the estimated cost decides which weights pass the screen, and the objective decides which of them is chosen. When the objective favors larger weights, errors in the estimated cost can lead the rule to select weights that exceed the true budget. On the logs, the cost of calibrated re-ranking for the positive-trained models is understated, so weights that truly exceed the budget pass the screen, and for \ptOverFourCalPosLog{} of these seven pairs the objective peaks at one of them (Section~\ref{sec:budget-cost}). On a 1\% uniform subsample the cost estimates show no comparable understatement in the median, but they often get the direction of the change wrong. Under rule A this noise rarely matters, because the objective is flat and the rule mostly keeps $\lambda=0$, with few violations and little diversity. Once the objective can move, under rule B or in the hybrid rule of Appendix~\ref{app:own}, which pairs a 1\% subsample for the budget with the rising log objective, the noise turns into violations. Even complete data leave some uncertainty: weights chosen on the complete feedback of one half of the users exceeded the budget on the other half in \pct{\splitViolDense} of the checks, mostly by small margins (Section~\ref{sec:budget-split}).

\subsection{When sparse evaluation ranks models wrongly}
\label{sec:disc-rank}

Ranking agreement did not fall in proportion to how little was observed: a 1\% uniform sample kept most of it. It fell where the way feedback was observed gave some models an advantage that full observation does not confirm: on the logs, through exposure and popularity drift (Sections~\ref{sec:sens-threshold} and~\ref{sec:agree-spade}), and with labels or candidate sets built from logged or popularity-weighted data (Section~\ref{sec:sens-duration} and Appendix~\ref{app:neg100}). Whether such an effect overturns a ranking depends on its size relative to the true differences between models. Log-Full keeps the large gap between the two training inputs but reverses the smaller differences among the positive-trained models, a dependence on the compared models that Pereira et al.~\cite{pereira2026sampling} also reported. For the same reason, data that rank models well can still misjudge the small change that a re-ranker makes to one model (Section~\ref{sec:agree-flips}).

\subsection{Recommendations}
\label{sec:disc-rec}

\paragraph{Check the cost curve near the budget on randomized exposure.} A median cost that agrees with full observation does not show whether a given model's weights are admissible (Section~\ref{sec:budget-cost}). What can be checked is the cost curve of the model and re-ranker that will be deployed, for the values of $\lambda$ near the budget, on randomly exposed feedback large enough to resolve small differences in cost. In our exploratory hybrid check (Appendix~\ref{app:own}), a uniform subsample of half A screened the weights against the budget and the logs supplied the objective. Raising the subsample from 1\% to 5\%, from about \expPerUserOne{} to about \expPerUserFive{} videos per user, reduced the share of choices exceeding twice the budget on half B from \pct{\hybSevOne} to \pct{\hybSevFive}, and for calibrated re-ranking of the positive-trained models from \pct{\hybSevCalPosOne} to \pct{\hybSevCalPosFive}.

\paragraph{Report violations and gains on held-out users.} A selection procedure should be reported with both its excess over the budget and its gain on the objective, ideally on users outside the choice. Regret alone can mislead: it rewards a weight beyond the budget that buys more diversity than any admissible weight, and in our data it would have made the logs look like the better place to tune $\lambda$ (Section~\ref{sec:budget-other}). For ILD-Liked0, the number of users with at least two hits shows how many lists can contribute a nonzero value at all.

\paragraph{When comparing models, check what the data reward.} Metrics that average over hits, such as SPADE and ILD-Liked, measure the composition of the hits, which on logs is shaped by the observation process. They should be reported with counterparts that keep the number of hits, such as SPADE@k and ILD-Rel. When a ranking changes with the relevance threshold, re-evaluating on only the items each user played shows whether it is sensitive to the candidate set, and so possibly to exposure. Label adjustments estimated on logs should be checked on randomly exposed data, and list-only metrics reported with full candidates.

\subsection{Relation to previous findings}
\label{sec:disc-prior}

Our subsampled settings follow the simulated logging of Pereira et al.~\cite{pereira2025reliability,pereira2026sampling} and extend it to beyond-accuracy metrics and re-rankers. With full candidates, the real logs agree with the fully observed NDCG ranking less than any of the three simulated policies, so conclusions from simulated logging on KuaiRec may be optimistic about real logs; ranking only the played items helped on the real logs, as they found for large exposed sets. Under our temporal split the overall agreement is positive, unlike under the random hold-out of Parajuli et al.~\cite{parajuli2026convergent}, but only because of the contrast between training inputs (Section~\ref{sec:agree-logs}). Carrying the terms of Beel~\cite{beel2026ndcg} over from algorithm selection to tuning, a weight selected offline is a conclusion that can fail under fuller observation, depending on whether the validation data are sparse, logged or both.

\subsection{Limitations}
\label{sec:disc-limits}

Our results come from one short-video platform and a reference of 1,411 selected users and 3,327 selected videos, completed by inserting the missing videos into the users' feeds over 15 days; users may watch inserted videos differently from videos they chose. The log settings differ from the reference in exposure, user population and time. The fully observed users' own logs remove the difference in population but cover a different catalog (Section~\ref{sec:data-construction}). For the ranking of models, KuaiRec offers no way to separate exposure from population.

The repeated hold-out is not a test on new users, since all fully observed users had entered earlier analyses, and like our other comparisons it concerns fixed models offline, not performance after deployment (Section~\ref{sec:data-construction}). Relevance is a watch-ratio threshold, a proxy that depends strongly on video length; the duration-adjusted label weakens this dependence but is itself fitted to the logs. We studied seven classical model families, two greedy category-based re-rankers and two selection rules; sequential and graph-based models, and other procedures such as inspecting a Pareto front, remain to be tested. Finally, Kendall's $\tau$ over 14 models has limited resolution, and some metrics, ILD-Liked in particular, are unreliable even between two fully observed halves.

%% file: sections/conclusion.tex
\section{Conclusion}
\label{sec:conclusion}

We used the fully observed matrix of KuaiRec to check two offline decisions: the choice of a re-ranking weight under an accuracy budget, and the ranking of recommenders by accuracy and beyond-accuracy metrics.

For the first, a fixed 2\% NDCG budget was often broken when $\lambda$ was chosen on the platform's logs. Weights chosen on other users' logs exceeded twice the budget on held-out users far more often than weights chosen on fully observed feedback (\splitSevLogPct\% against \splitSevDensePct\% of the checks), above all for calibrated re-ranking of the positive-trained models (\splitSevCalPosLogPct\% against none), and they bought less diversity. On the logs, calibrated re-ranking looked cheaper than it was, especially when it lengthened the recommended videos, which is consistent with the platform showing long videos mainly to users who liked them. Uniform subsamples showed no such understatement in the median but often got the direction of the cost wrong; under our rule this did little harm only because the rule rarely re-ranked.

For the second, with full candidates, 1\% uniform subsamples largely preserved the fully observed ranking of the base models for NDCG and for most beyond-accuracy metrics. Other users' logs kept the coarse contrast between the two training inputs but largely reversed the order among the positive-trained models, and their SPADE ranking barely agreed with the reference. Data that rank models well can still misjudge the direction of a re-ranker's effect, because that effect is much smaller than the differences between models.

In practice, the cost of re-ranking near the budget should be estimated on randomly exposed feedback for the model to be deployed, and a selection procedure should be judged by its violations and its gains on users who took no part in the choice. Whether these patterns hold elsewhere can be tested only with comparable data from other platforms.

%% file: sections/appendix.tex
\section{Models and Hyperparameters}
\label{app:models}

Table~\ref{tab:hyper} lists the hyperparameter grids and the selected values. Each configuration was trained on the training segment of the large matrix and scored by NDCG@10 on the validation segment, for all users with at least one validation positive under the main relevance label, ranking every video not in the user's training history. Item- and user-based nearest neighbours use cosine similarity on binary interactions and keep the $k$ most similar neighbours. WMF is implicit alternating least squares with confidence $1+\alpha\cdot$watch ratio, solved by three conjugate-gradient steps per half-iteration. BPR is matrix factorization with item biases, trained with Adam and uniform negative sampling; it is evaluated every two epochs on a fixed random sample of 2,000 validation users and stopped after three evaluations without improvement, up to 30 epochs. The item-mean model scores a video by its mean watch ratio (all plays) or its share of positive plays (positives), shrunk toward the global mean with a damping weight $m$.

\begin{table}[h]
\caption{Hyperparameter grids and selected values (validation NDCG@10). For BPR the selected number of epochs results from early stopping.}
\label{tab:hyper}
\footnotesize
\begin{tabular}{@{}l l l l@{}}
\toprule
Family & Grid & All plays & Positives \\
\midrule
Popularity & -- & -- & -- \\
Item mean & $m \in \{0, 10, 100\}$ & $m=100$ & $m=10$ \\
ItemKNN & $k \in \{50, 200, 1000\}$ & $k=1000$ & $k=50$ \\
UserKNN & $k \in \{50, 200, 1000\}$ & $k=50$ & $k=50$ \\
EASE & $\lambda \in \{50, 200, 1000, 5000, 20000\}$ & $\lambda=50$ & $\lambda=200$ \\
WMF & \makecell[l]{64 factors, 15 iterations,\\ reg $\in \{0.1, 1, 10\}$, $\alpha \in \{1, 10\}$} & reg $=0.1$, $\alpha=1$ & reg $=10$, $\alpha=1$ \\
BPR & \makecell[l]{64 factors, lr $\in \{10^{-3}, 5\cdot 10^{-3}\}$,\\ reg $\in \{10^{-6}, 10^{-4}\}$} & \makecell[l]{lr $=5\cdot 10^{-3}$, reg $=10^{-6}$,\\ 4 epochs} & \makecell[l]{lr $=5\cdot 10^{-3}$, reg $=10^{-6}$,\\ 16 epochs} \\
\bottomrule
\end{tabular}
\end{table}

\section{Choosing \texorpdfstring{$\lambda$}{lambda}: Full Tables}
\label{app:rq2}

Table~\ref{tab:heldout-more} extends the held-out check of Section~\ref{sec:budget-split} to budgets of 1\% and 5\% and to rule B, and gives the median regret of rule A; there $\lambda^*$ is the value the rule selects on the fully observed labels of half B. Table~\ref{tab:budget-more} gives two further checks in which the choice is evaluated on all 1,411 fully observed users: (a) one selection on the complete validation data of each setting, and (b) 100 bootstrap resamples of the validation users. Dense-Boot in (b) chooses and checks on the same users and is therefore optimistic: \rqsevBoot{} of its choices exceed twice the budget, against \splitSevDense{} of the dense choices checked on held-out users.

\begin{table}[h]
\caption{Choices checked on held-out half B, as in Table~\ref{tab:budget}: median regret of rule A with a 2\% budget (in percent of the objective at $\lambda^*$), and the shares of choices that keep $\lambda=0$ and that lose more than twice the budget for rule A with budgets of 1\% and 5\% and for rule B (maximize Ser-Pop) with 2\%, with the mean true NDCG loss of rule B in percent.}
\label{tab:heldout-more}
\footnotesize
\setlength{\tabcolsep}{3.5pt}
\begin{tabular}{@{}l *{8}{c}@{}}
\toprule
\input{generated/tab_heldout_more.tex} 
\bottomrule
\end{tabular}
\end{table}

\begin{table}[h]
\caption{Rule A with a 2\% budget, with the choice checked on all 1,411 fully observed users. Columns as in Table~\ref{tab:budget}, without the column for the positive-trained models. Block (a) counts decisions: 28 pairs, times three mask seeds for the subsampled settings; in its first row $\lambda$ is chosen on the labels on which it is checked, so the budget holds by construction and the row shows how much diversity the budget allows. Block (b) pools 100 bootstrap selections per pair (and seed).}
\label{tab:budget-more}
\footnotesize
\setlength{\tabcolsep}{4pt}
\begin{tabular}{@{}l *{5}{c}@{}}
\toprule
\input{generated/tab_budget_more.tex} 
\bottomrule
\end{tabular}
\end{table}

Tables~\ref{tab:rq2}--\ref{tab:rq2-a2} report the resampled selections of every setting, with three outcomes not shown elsewhere: the shares of selections that recover $\lambda^*$ (here selected on all 1,411 fully observed users) and that exceed it, and the median regret. Each row pools 100 bootstrap selections for each of the 28 pairs (and three seeds for subsampled settings). Table~\ref{tab:rq2} is the main analysis. Rule A2 is rule A with the originally planned objective ILD-Liked. On the log test segment, ILD-Liked is defined for only 58 of the 126 configurations of the ranking analysis, which is why rule A uses ILD-Liked0. A value of $\lambda$ whose objective is undefined (fewer than 30 users with at least two hits) cannot be selected, and if $\lambda=0$ is undefined as well, the base model and re-ranker are excluded; a dash marks a setting in which no selection could be made.

\begin{table}[h]
\caption{Rule A with a 2\% budget (main analysis): shares of selections that keep $\lambda=0$, recover $\lambda^*$ or exceed it; median regret in percent of the objective at $\lambda^*$; shares that violate the budget and that violate it severely (true loss above 4\%); mean true NDCG loss in percent.}
\label{tab:rq2}
\footnotesize
\setlength{\tabcolsep}{4pt}
\begin{tabular}{@{}l *{7}{c}@{}}
\toprule
\input{generated/tab_rq2_base_A_2.tex} 
\bottomrule
\end{tabular}
\end{table}

\begin{table}[h]
\caption{Rule A with a 1\% budget; columns as in Table~\ref{tab:rq2}.}
\label{tab:rq2-a1}
\footnotesize
\setlength{\tabcolsep}{4pt}
\begin{tabular}{@{}l *{7}{c}@{}}
\toprule
\input{generated/tab_rq2_base_A_1.tex} 
\bottomrule
\end{tabular}
\end{table}

\begin{table}[h]
\caption{Rule A with a 5\% budget.}
\label{tab:rq2-a5}
\footnotesize
\setlength{\tabcolsep}{4pt}
\begin{tabular}{@{}l *{7}{c}@{}}
\toprule
\input{generated/tab_rq2_base_A_5.tex} 
\bottomrule
\end{tabular}
\end{table}

\begin{table}[h]
\caption{Rule B (maximize Ser-Pop) with a 2\% budget.}
\label{tab:rq2-b}
\footnotesize
\setlength{\tabcolsep}{4pt}
\begin{tabular}{@{}l *{7}{c}@{}}
\toprule
\input{generated/tab_rq2_base_B_2.tex} 
\bottomrule
\end{tabular}
\end{table}

\begin{table}[h]
\caption{Rule A2 (maximize ILD-Liked) with a 2\% budget.}
\label{tab:rq2-a2}
\footnotesize
\setlength{\tabcolsep}{4pt}
\begin{tabular}{@{}l *{7}{c}@{}}
\toprule
\input{generated/tab_rq2_base_A2_2.tex} 
\bottomrule
\end{tabular}
\end{table}

\section{Choices on Own Logs and With a Hybrid Rule}
\label{app:own}

Table~\ref{tab:own} extends Table~\ref{tab:budget}; all choices use rule A with a 2\% budget and are checked on half B as in Section~\ref{sec:budget-split}. ``Matched $n$'' chooses on random subsets of the log users as large as half A, which changes the log-based choice from split to split. Log-NT uses the other users' validation logs restricted to the 7,401 videos outside the fully observed catalog, the same videos as the own logs, so Own logs and Log-NT differ only in who the users are. ``Own logs, half B'' chooses on the logs of the users on whom the choice is checked.

The log users are eight times as many as a half, but their number is not the cause of the excess: with matched $n$, \splitSevLogMatched{} of the Log-Full choices exceed twice the budget, and \splitSevCalPosLogMatched{} of the calibrated choices for the positive-trained models. Restricting the other users' logs to the videos of the own logs makes them worse rather than better (\splitNtSevCalPos{} for the calibrated positive-trained pairs).

\begin{table}[h]
\caption{Further choices checked on half B (rule A, 2\% budget, mean over 100 splits). Columns: share of choices that keep $\lambda=0$; shares whose true NDCG loss exceeds 2\% and 4\%; share above 4\% among the choices with $\lambda>0$, pooled over splits and pairs; share above 4\% among the calibrated choices for the seven positive-trained models; mean gain in ILD-Liked0. Last block: exploratory hybrid rule, in which a uniform subsample of half A decides which weights pass the budget and the Log-Full validation data supply the objective (three masks per density).}
\label{tab:own}
\footnotesize
\setlength{\tabcolsep}{4pt}
\begin{tabular}{@{}l *{6}{c}@{}}
\toprule
\input{generated/tab_step6.tex} 
\bottomrule
\end{tabular}
\end{table}

Outside the fully observed catalog, validation positives are scarce (median \ownValPosMed{} per fully observed user; \ownUsersNoPos{} of the 1,411 users have none), so choices on own logs, and on Log-NT with as many users as half A, often keep $\lambda=0$. Among the choices that re-rank, \splitOwnSevNonzeroPct\% of those on own logs and \splitNtMatchedSevNonzeroPct\% of those on Log-NT (matched $n$) exceed the budget twofold, against \splitDenseSixSevNonzeroPct\% of the dense choices. One choice on the complete own logs, checked on all 1,411 users, gives \ptOverFourOwn{} severe violations among the 28 pairs (Log-Full \ptOverFourLog{}, Log-NT \ptOverFourNt{}); over 100 bootstrap resamples of the users the share is \bootSevOwn{}.

We also checked whether the logs reward calibrated re-ranking because the platform's exposure follows the user's history. For each user we compared the average weight that the training history gives to a video's categories with the average over the user's candidate videos. This ratio is \alignOwnExposed{} for the fully observed users' logged plays outside the fully observed catalog, \alignOwnPos{} for their logged positives and \alignTruthPos{} for their positives under full observation; paired over users, the logged positives are \alignPairPct\% more concentrated in the history categories (95\% bootstrap interval \alignPairLo{} to \alignPairHi{}).

The last block of Table~\ref{tab:own} tests, as an exploratory check, the hybrid rule discussed in Section~\ref{sec:discussion}. A weight is admissible if its NDCG on a uniform subsample of half A (1\%, 5\% or 16\% of the ratings) is at least 98\% of the NDCG at $\lambda=0$; among the admissible weights the rule takes the one with the largest ILD-Liked0 on the complete Log-Full validation data, with ties going to the smaller weight. Its severe violations (\hybSevOne{}, \hybSevFive{} and \hybSevSixteen{} at 1\%, 5\% and 16\%) stay above those of the dense choices (\splitDenseSixSev{}), and its gain in ILD-Liked0 is little more than half of theirs. At 5\% and 16\%, most violations come from the models trained on all plays, whose near-random NDCG a sparse subsample cannot measure to within 2\%; for calibrated re-ranking of the positive-trained models the shares are \hybSevCalPosOne{}, \hybSevCalPosFive{} and \hybSevCalPosSixteen{}, against \splitLogSixSevCalPos{} on Log-Full alone. Because the log objective keeps rising with $\lambda$, the rule moves to the largest weight the subsample admits, so errors in the estimated cost become violations; used alone, the 1\% subsample avoided them only because its objective was flat.

\section{Ranking Agreement With Intervals}
\label{app:rq1}

Tables~\ref{tab:ci-full}--\ref{tab:ci-neg} give Kendall's $\tau$ for every metric, setting and candidate set. For the log settings the brackets give 95\% bootstrap intervals (1,000 resamples of users on each side); for the subsampled settings the parentheses give the minimum and maximum over three seeds. A dash marks a metric that was undefined for too many models; $^{*}$ marks a value from which at least one model was dropped because fewer than 30 users had a defined value. ILD-Liked appears only here, because it is undefined in most sparse settings. Coverage is computed over the whole set of users, and resampling users with replacement lowers it systematically, so its percentile intervals do not cover the point estimate reliably; we report coverage without bootstrap intervals.

Two further checks concern the log settings. To compare with Parajuli et al.~\cite{parajuli2026convergent}, we held out five random interactions of each of the 7,176 users of the large matrix and retrained the base models on the rest with the same hyperparameters. Ranked on the held-out interactions, each user's list drawn from every video outside the user's training data, the models agree with the ranking of the same retrained models under full observation at $\tau=$~\tauSoneE{} (95\% bootstrap interval \tauSoneELo{} to \tauSoneEHi{}); Parajuli et al.\ report $-0.25$ ($-0.36$ to $-0.13$). This comparison involves all users of the large matrix and differs from the one in Section~\ref{sec:data-construction}, which scores only the fully observed users on their own logs. Second, over 1,000 random subsets of 3 to 13 base models, mean NDCG agreement is \subRandLogBase{} on Log-Full and \subRandUniOneBase{} under Uniform~1\%, close to the values for all 14 models.

\begin{table}[h]
\caption{Kendall's $\tau$ with intervals, full candidate set (14 base models).}
\label{tab:ci-full}
\scriptsize
\setlength{\tabcolsep}{2pt}
\resizebox{\linewidth}{!}{%
\begin{tabular}{@{}l *{9}{c}@{}}
\toprule
\input{generated/tab_rq1_ci_full.tex} 
\bottomrule
\end{tabular}}
\end{table}

\begin{table}[h]
\caption{Kendall's $\tau$ with intervals, test-item candidate set (14 base models).}
\label{tab:ci-test}
\scriptsize
\setlength{\tabcolsep}{2pt}
\resizebox{\linewidth}{!}{%
\begin{tabular}{@{}l *{9}{c}@{}}
\toprule
\input{generated/tab_rq1_ci_test.tex} 
\bottomrule
\end{tabular}}
\end{table}

\begin{table}[h]
\caption{Kendall's $\tau$ with intervals, 1+100 candidate set (14 base models).}
\label{tab:ci-neg}
\scriptsize
\setlength{\tabcolsep}{2pt}
\resizebox{\linewidth}{!}{%
\begin{tabular}{@{}l *{9}{c}@{}}
\toprule
\input{generated/tab_rq1_ci_neg100.tex} 
\bottomrule
\end{tabular}}
\end{table}

\section{SPADE on the Logs}
\label{app:spade}

To find out why SPADE agrees in the subsampled settings but not on the logs, we compared, for each of the 14 base models at $\lambda=0$, the hits it obtains under full observation and on Log-Small. Log-Small has the same catalog as the fully observed matrix, so popularity is computed over the same videos on both sides; similarity is scaled over each user's candidates, which on Log-Small exclude the videos the user had already watched. Table~\ref{tab:spade} reports, for each model, the mean SPADE value of its hits, the mean popularity percentile of its hits among the fully observed videos (training-period plays), and the number of hits per user in the top 10.

Under full observation, the Spearman correlation across models between a model's mean SPADE and the popularity of its hits is only \spadeHitpopRhoTruth{}. On Log-Small, the hits of only \spadeHigherCount{} of the 14 models are more popular than under full observation, the range of hit popularity across models is wider (\spadeHitpopRangeLog{} against \spadeHitpopRangeTruth{}), and the correlation is stronger (\spadeHitpopRhoLog{}). Exposure therefore does not concentrate the logged hits on popular videos; it spreads their popularity, and SPADE then mostly measures it. Section~\ref{sec:agree-spade} traces the spread to popularity drift. The relevant test items of the log users have a mean popularity percentile of \driftPctLog{} among the fully observed videos, against \driftPctTruth{} for the positives of the fully observed matrix: they are concentrated on videos that were unpopular in training, gained plays afterwards and, among the pairs the log users had not yet watched, had the highest test-period positive rates. Models whose hits fall on these videos, above all the item-mean models, receive high SPADE values on the logs.

\begin{table}[h]
\caption{Hits of the 14 base models at $\lambda=0$ under full observation and on Log-Small (full candidate set, relevance threshold 2): mean SPADE value of the hits, mean popularity percentile of the hits among the fully observed videos, and hits per user in the top 10.}
\label{tab:spade}
\footnotesize
\setlength{\tabcolsep}{4pt}
\begin{tabular}{@{}l *{6}{c}@{}}
\toprule
\input{generated/tab_spade.tex} 
\bottomrule
\end{tabular}
\end{table}

\section{The 1+100 Candidate Set Under the Duration-Adjusted Label}
\label{app:neg100}

The duration-adjusted label of Section~\ref{sec:sens-duration} exposes a weakness of the 1+100 candidate set in the weighted subsamples. Under the duration-adjusted label, NDCG agreement with 1+100 candidates drops from \tauNdcgPopOneNeg{} to \onebPopOneNegDur{} under Pop~1\% and from \tauNdcgPosOneNeg{} to \onebPosOneNegDur{} under Pos~1\%, but stays at \onebUniOneNegDur{} under Uniform~1\%. In the weighted subsamples, the known positives are popular videos (mean popularity percentile \negPosPctMin{} to \negPosPctMax{}), while the sampled negatives are average (\negNegPct{}). A model can therefore score well by ranking popular videos first. Under the main label this tendency is masked by the stronger signal of video length, which the sparse and the full evaluation share. Once that signal is removed, the popularity tilt dominates: under Pop~1\%, the Spearman correlation between a configuration's sparse NDCG and the popularity of its lists rises from \negSparsePopMain{} to \negSparsePopDur{}, whereas under full observation it stays at \negTruthPopMain{} and \negTruthPopDur{}.

%% file: generated/tab_heldout_more.tex
& \multicolumn{1}{c}{Rule A, 2\%} & \multicolumn{2}{c}{Rule A, 1\%} & \multicolumn{2}{c}{Rule A, 5\%} & \multicolumn{3}{c}{Rule B, 2\%} \\
\cmidrule(lr){2-2}\cmidrule(lr){3-4}\cmidrule(lr){5-6}\cmidrule(l){7-9}
Setting & Regret (\%) & $\lambda{=}0$ & Severe & $\lambda{=}0$ & Severe & $\lambda{=}0$ & Severe & NDCG loss (\%) \\
\midrule
Dense, half A & 0.0 & 0.17 & 0.09 & 0.09 & 0.03 & 0.47 & 0.02 & $-$3.4 \\
Uniform 16\%, half A & 1.9 & 0.47 & 0.12 & 0.33 & 0.03 & 0.45 & 0.06 & $-$2.9 \\
Uniform 1\%, half A & 3.7 & 0.93 & 0.04 & 0.91 & 0.00 & 0.51 & 0.10 & $-$1.3 \\
Pop 1\%, half A & 3.5 & 0.90 & 0.05 & 0.86 & 0.00 & 0.51 & 0.08 & $-$1.9 \\
Pos 1\%, half A & 2.9 & 0.73 & 0.02 & 0.68 & 0.00 & 0.55 & 0.06 & $-$2.9 \\
\midrule
Log-Small & 1.0 & 0.14 & 0.25 & 0.04 & 0.07 & 0.14 & 0.21 & +3.2 \\
Log-Full & 1.8 & 0.21 & 0.35 & 0.00 & 0.20 & 0.25 & 0.35 & +6.1 \\

%% file: generated/tab_budget_more.tex
Setting & $\lambda{=}0$ & Loss ${>}2\%$ & Loss ${>}4\%$ & NDCG loss (\%) & ILD-Lk0 gain \\
\midrule
\multicolumn{6}{@{}l}{\emph{(a) One selection on the complete validation data, checked on all 1,411 ground-truth users}} \\
\quad Fully observed ($\lambda^*$) & 2/28 & 0/28 & 0/28 & $-$3.1 & 0.022 \\
\quad Uniform 16\% & 30/84 & 7/84 & 3/84 & $-$1.9 & 0.012 \\
\quad Uniform 1\% & 75/84 & 5/84 & 3/84 & +0.3 & 0.004 \\
\quad Pop 1\% & 72/84 & 6/84 & 3/84 & +0.3 & 0.005 \\
\quad Pos 1\% & 54/84 & 2/84 & 1/84 & +0.2 & 0.007 \\
\quad Log-Small & 4/28 & 9/28 & 5/28 & +2.4 & 0.014 \\
\quad Log-Full & 6/28 & 11/28 & 7/28 & +4.2 & 0.013 \\
\multicolumn{6}{@{}l}{\emph{(b) Share over 100 bootstrap resamples of the validation users, checked on the same 1,411 users}} \\
\quad Dense-Boot & 0.11 & 0.11 & 0.02 & $-$2.8 & 0.022 \\
\quad Uniform 16\% & 0.39 & 0.14 & 0.06 & $-$1.2 & 0.012 \\
\quad Uniform 1\% & 0.91 & 0.05 & 0.02 & +0.3 & 0.004 \\
\quad Pop 1\% & 0.87 & 0.07 & 0.03 & +0.3 & 0.005 \\
\quad Pos 1\% & 0.67 & 0.02 & 0.01 & +0.2 & 0.006 \\
\quad Log-Small & 0.16 & 0.32 & 0.19 & +1.7 & 0.016 \\
\quad Log-Full & 0.20 & 0.45 & 0.31 & +3.4 & 0.015 \\

%% file: generated/tab_rq2_base_A_2.tex
Setting & $\lambda{=}0$ & $\lambda{=}\lambda^*$ & $\lambda{>}\lambda^*$ & Regret (\%) & Violated & Severe & NDCG loss (\%) \\
\midrule
Dense-Boot & 0.11 & 0.66 & 0.17 & 0.0 & 0.11 & 0.02 & $-$2.8 \\
\midrule
Uniform 16\% & 0.39 & 0.16 & 0.19 & 1.8 & 0.14 & 0.06 & $-$1.2 \\
Uniform 5\% & 0.67 & 0.11 & 0.09 & 2.6 & 0.08 & 0.03 & $-$0.6 \\
Uniform 1\% & 0.91 & 0.08 & 0.05 & 3.2 & 0.05 & 0.02 & +0.3 \\
Pop 16\% & 0.32 & 0.17 & 0.21 & 1.8 & 0.16 & 0.09 & $-$1.1 \\
Pop 1\% & 0.87 & 0.08 & 0.07 & 2.7 & 0.07 & 0.03 & +0.3 \\
Pos 16\% & 0.18 & 0.43 & 0.13 & 0.1 & 0.08 & 0.05 & $-$2.6 \\
Pos 1\% & 0.67 & 0.09 & 0.05 & 2.6 & 0.02 & 0.01 & +0.2 \\
\midrule
Log-Small & 0.16 & 0.18 & 0.33 & 1.0 & 0.32 & 0.19 & +1.7 \\
Log-Full & 0.20 & 0.13 & 0.45 & 1.2 & 0.45 & 0.31 & +3.4 \\

%% file: generated/tab_rq2_base_A_1.tex
Setting & $\lambda{=}0$ & $\lambda{=}\lambda^*$ & $\lambda{>}\lambda^*$ & Regret (\%) & Violated & Severe & NDCG loss (\%) \\
\midrule
Dense-Boot & 0.17 & 0.67 & 0.17 & 0.0 & 0.12 & 0.03 & $-$3.3 \\
\midrule
Uniform 16\% & 0.46 & 0.21 & 0.22 & 1.1 & 0.18 & 0.11 & $-$1.4 \\
Uniform 5\% & 0.71 & 0.19 & 0.12 & 1.5 & 0.12 & 0.07 & $-$0.7 \\
Uniform 1\% & 0.92 & 0.16 & 0.05 & 2.6 & 0.05 & 0.05 & +0.3 \\
Pop 16\% & 0.39 & 0.21 & 0.26 & 1.1 & 0.25 & 0.14 & $-$1.2 \\
Pop 1\% & 0.88 & 0.15 & 0.07 & 2.6 & 0.07 & 0.06 & +0.3 \\
Pos 16\% & 0.24 & 0.46 & 0.17 & 0.0 & 0.14 & 0.06 & $-$3.0 \\
Pos 1\% & 0.71 & 0.18 & 0.08 & 1.8 & 0.06 & 0.02 & +0.2 \\
\midrule
Log-Small & 0.21 & 0.25 & 0.35 & 0.3 & 0.36 & 0.26 & +1.6 \\
Log-Full & 0.26 & 0.15 & 0.48 & 0.1 & 0.49 & 0.39 & +2.9 \\

%% file: generated/tab_rq2_base_A_5.tex
Setting & $\lambda{=}0$ & $\lambda{=}\lambda^*$ & $\lambda{>}\lambda^*$ & Regret (\%) & Violated & Severe & NDCG loss (\%) \\
\midrule
Dense-Boot & 0.09 & 0.67 & 0.16 & 0.0 & 0.09 & 0.00 & $-$1.4 \\
\midrule
Uniform 16\% & 0.31 & 0.13 & 0.13 & 2.4 & 0.08 & 0.01 & $-$0.7 \\
Uniform 5\% & 0.60 & 0.11 & 0.07 & 3.3 & 0.04 & 0.01 & $-$0.3 \\
Uniform 1\% & 0.89 & 0.07 & 0.04 & 5.5 & 0.03 & 0.00 & +0.3 \\
Pop 16\% & 0.28 & 0.18 & 0.15 & 2.4 & 0.10 & 0.00 & $-$0.8 \\
Pop 1\% & 0.84 & 0.08 & 0.06 & 4.6 & 0.04 & 0.01 & +0.5 \\
Pos 16\% & 0.16 & 0.48 & 0.10 & 0.0 & 0.04 & 0.00 & $-$1.6 \\
Pos 1\% & 0.65 & 0.08 & 0.04 & 4.4 & 0.01 & 0.00 & +0.3 \\
\midrule
Log-Small & 0.10 & 0.15 & 0.26 & 1.7 & 0.22 & 0.05 & +2.1 \\
Log-Full & 0.09 & 0.08 & 0.44 & 2.1 & 0.41 & 0.17 & +4.5 \\

%% file: generated/tab_rq2_base_B_2.tex
Setting & $\lambda{=}0$ & $\lambda{=}\lambda^*$ & $\lambda{>}\lambda^*$ & Regret (\%) & Violated & Severe & NDCG loss (\%) \\
\midrule
Dense-Boot & 0.47 & 0.72 & 0.18 & 0.0 & 0.01 & 0.00 & $-$3.7 \\
\midrule
Uniform 16\% & 0.45 & 0.44 & 0.36 & 0.1 & 0.09 & 0.04 & $-$3.1 \\
Uniform 5\% & 0.46 & 0.37 & 0.39 & 0.3 & 0.12 & 0.06 & $-$2.7 \\
Uniform 1\% & 0.46 & 0.34 & 0.42 & 0.5 & 0.19 & 0.12 & $-$1.3 \\
Pop 16\% & 0.45 & 0.48 & 0.34 & 0.0 & 0.10 & 0.06 & $-$3.0 \\
Pop 1\% & 0.46 & 0.35 & 0.41 & 0.4 & 0.17 & 0.09 & $-$1.9 \\
Pos 16\% & 0.48 & 0.65 & 0.22 & 0.0 & 0.05 & 0.03 & $-$3.4 \\
Pos 1\% & 0.54 & 0.47 & 0.28 & 0.1 & 0.09 & 0.06 & $-$2.9 \\
\midrule
Log-Small & 0.18 & 0.18 & 0.65 & 1.4 & 0.36 & 0.22 & +2.2 \\
Log-Full & 0.23 & 0.19 & 0.63 & 2.4 & 0.45 & 0.34 & +4.5 \\

%% file: generated/tab_rq2_base_A2_2.tex
Setting & $\lambda{=}0$ & $\lambda{=}\lambda^*$ & $\lambda{>}\lambda^*$ & Regret (\%) & Violated & Severe & NDCG loss (\%) \\
\midrule
Dense-Boot & 0.10 & 0.62 & 0.19 & 0.0 & 0.16 & 0.04 & $-$0.3 \\
\midrule
Uniform 16\% & 0.14 & 0.20 & 0.20 & 0.3 & 0.18 & 0.02 & +1.0 \\
Uniform 5\% & 0.42 & 0.14 & 0.19 & 1.1 & 0.17 & 0.05 & +0.8 \\
Uniform 1\% & -- & -- & -- & -- & -- & -- & -- \\
Pop 16\% & 0.12 & 0.30 & 0.12 & 0.3 & 0.10 & 0.02 & +0.8 \\
Pop 1\% & -- & -- & -- & -- & -- & -- & -- \\
Pos 16\% & 0.13 & 0.51 & 0.08 & 0.0 & 0.07 & 0.02 & +1.0 \\
Pos 1\% & 0.21 & 0.18 & 0.07 & 0.9 & 0.05 & 0.01 & +0.6 \\
\midrule
Log-Small & 0.04 & 0.15 & 0.53 & 0.0 & 0.52 & 0.28 & +3.4 \\
Log-Full & 0.09 & 0.09 & 0.64 & $-$0.8 & 0.64 & 0.46 & +5.7 \\

%% file: generated/tab_step6.tex
Setting & $\lambda{=}0$ & Loss ${>}2\%$ & Loss ${>}4\%$ & ${>}4\%$ if $\lambda{>}0$ & Pos.\ calib.\ ${>}4\%$ & ILD-Lk0 gain \\
\midrule
Dense, half A & 0.12 & 0.20 & 0.05 & 0.06 & 0.00 & 0.021 \\
Log-Full & 0.21 & 0.38 & 0.23 & 0.30 & 0.56 & 0.013 \\
Log-Full, matched $n$ & 0.29 & 0.39 & 0.29 & 0.41 & 0.54 & 0.013 \\
Log-Small, matched $n$ & 0.27 & 0.30 & 0.19 & 0.26 & 0.18 & 0.015 \\
Log-NT & 0.25 & 0.53 & 0.42 & 0.55 & 0.69 & 0.010 \\
Log-NT, matched $n$ & 0.64 & 0.22 & 0.18 & 0.49 & 0.45 & 0.005 \\
Own logs, half A & 0.65 & 0.25 & 0.21 & 0.60 & 0.55 & 0.007 \\
Own logs, half B & 0.65 & 0.26 & 0.21 & 0.61 & 0.54 & 0.007 \\
\midrule
Uniform 1\%, half A + Log-Full & 0.22 & 0.31 & 0.21 & 0.27 & 0.31 & 0.012 \\
Uniform 5\%, half A + Log-Full & 0.23 & 0.22 & 0.12 & 0.16 & 0.06 & 0.011 \\
Uniform 16\%, half A + Log-Full & 0.19 & 0.19 & 0.10 & 0.13 & 0.03 & 0.012 \\

%% file: generated/tab_rq1_ci_full.tex
Metric & Log-Full & Log-Small & Uniform 1\% & Uniform 5\% & Uniform 16\% & Pop 1\% & Pop 16\% & Pos 1\% & Pos 16\% \\
\midrule
NDCG & \makecell{0.36\\[-1pt]{\scriptsize [0.25, 0.41]}} & \makecell{0.69\\[-1pt]{\scriptsize [0.65, 0.74]}} & \makecell{0.79\\[-1pt]{\scriptsize (0.74, 0.85)}} & \makecell{0.90\\[-1pt]{\scriptsize (0.87, 0.91)}} & \makecell{0.96\\[-1pt]{\scriptsize (0.93, 0.98)}} & \makecell{0.87\\[-1pt]{\scriptsize (0.87, 0.87)}} & \makecell{0.88\\[-1pt]{\scriptsize (0.87, 0.89)}} & \makecell{0.90\\[-1pt]{\scriptsize (0.89, 0.91)}} & \makecell{0.91\\[-1pt]{\scriptsize (0.91, 0.91)}} \\
Recall & \makecell{0.41\\[-1pt]{\scriptsize [0.34, 0.49]}} & \makecell{0.71\\[-1pt]{\scriptsize [0.63, 0.76]}} & \makecell{0.87\\[-1pt]{\scriptsize (0.82, 0.91)}} & \makecell{0.89\\[-1pt]{\scriptsize (0.85, 0.93)}} & \makecell{0.96\\[-1pt]{\scriptsize (0.93, 0.98)}} & \makecell{0.87\\[-1pt]{\scriptsize (0.82, 0.91)}} & \makecell{0.90\\[-1pt]{\scriptsize (0.87, 0.91)}} & \makecell{0.90\\[-1pt]{\scriptsize (0.89, 0.91)}} & \makecell{0.88\\[-1pt]{\scriptsize (0.87, 0.89)}} \\
Ser-Pop & \makecell{0.52\\[-1pt]{\scriptsize [0.45, 0.58]}} & \makecell{0.85\\[-1pt]{\scriptsize [0.80, 0.87]}} & \makecell{0.90\\[-1pt]{\scriptsize (0.87, 0.92)}} & \makecell{0.94\\[-1pt]{\scriptsize (0.89, 0.98)}} & \makecell{0.96\\[-1pt]{\scriptsize (0.95, 0.98)}} & \makecell{0.93\\[-1pt]{\scriptsize (0.90, 0.94)}} & \makecell{0.92\\[-1pt]{\scriptsize (0.89, 0.93)}} & \makecell{0.94\\[-1pt]{\scriptsize (0.93, 0.96)}} & \makecell{0.95\\[-1pt]{\scriptsize (0.93, 0.96)}} \\
SPADE & \makecell{0.05\\[-1pt]{\scriptsize [$-$0.05, 0.14]}} & \makecell{0.12\\[-1pt]{\scriptsize [0.05, 0.19]}} & \makecell{0.63\\[-1pt]{\scriptsize (0.43, 0.86)$^{*}$}} & \makecell{0.83\\[-1pt]{\scriptsize (0.82, 0.85)$^{*}$}} & \makecell{0.93\\[-1pt]{\scriptsize (0.91, 0.96)}} & \makecell{0.61\\[-1pt]{\scriptsize (0.43, 0.71)$^{*}$}} & \makecell{0.84\\[-1pt]{\scriptsize (0.80, 0.89)}} & \makecell{0.89\\[-1pt]{\scriptsize (0.87, 0.91)$^{*}$}} & \makecell{0.81\\[-1pt]{\scriptsize (0.69, 0.89)}} \\
SPADE@k & \makecell{0.54\\[-1pt]{\scriptsize [0.49, 0.60]}} & \makecell{0.76\\[-1pt]{\scriptsize [0.71, 0.82]}} & \makecell{0.89\\[-1pt]{\scriptsize (0.85, 0.93)}} & \makecell{0.95\\[-1pt]{\scriptsize (0.93, 0.96)}} & \makecell{0.96\\[-1pt]{\scriptsize (0.96, 0.98)}} & \makecell{0.87\\[-1pt]{\scriptsize (0.82, 0.91)}} & \makecell{0.88\\[-1pt]{\scriptsize (0.87, 0.89)}} & \makecell{0.83\\[-1pt]{\scriptsize (0.82, 0.85)}} & \makecell{0.87\\[-1pt]{\scriptsize (0.87, 0.87)}} \\
ILD-Lk & \makecell{0.20\\[-1pt]{\scriptsize [$-$0.07, 0.81]$^{*}$}} & \makecell{0.86\\[-1pt]{\scriptsize [0.36, 0.93]$^{*}$}} & --$^{*}$ & \makecell{0.68\\[-1pt]{\scriptsize (0.39, 0.97)$^{*}$}} & \makecell{0.57\\[-1pt]{\scriptsize (0.43, 0.71)$^{*}$}} & --$^{*}$ & \makecell{0.65\\[-1pt]{\scriptsize (0.44, 0.78)$^{*}$}} & \makecell{0.45\\[-1pt]{\scriptsize (0.36, 0.57)$^{*}$}} & \makecell{0.93\\[-1pt]{\scriptsize (0.78, 1.00)$^{*}$}} \\
ILD-Lk0 & \makecell{0.41\\[-1pt]{\scriptsize [0.30, 0.54]}} & \makecell{0.58\\[-1pt]{\scriptsize [0.49, 0.71]}} & \makecell{0.69\\[-1pt]{\scriptsize (0.66, 0.72)}} & \makecell{0.77\\[-1pt]{\scriptsize (0.69, 0.91)}} & \makecell{0.79\\[-1pt]{\scriptsize (0.74, 0.86)}} & \makecell{0.73\\[-1pt]{\scriptsize (0.71, 0.78)}} & \makecell{0.87\\[-1pt]{\scriptsize (0.85, 0.89)}} & \makecell{0.76\\[-1pt]{\scriptsize (0.69, 0.85)}} & \makecell{0.91\\[-1pt]{\scriptsize (0.91, 0.91)}} \\
ILD-Rel & \makecell{0.30\\[-1pt]{\scriptsize [0.20, 0.47]}} & \makecell{0.71\\[-1pt]{\scriptsize [0.60, 0.82]}} & \makecell{0.71\\[-1pt]{\scriptsize (0.63, 0.77)}} & \makecell{0.80\\[-1pt]{\scriptsize (0.76, 0.84)}} & \makecell{0.88\\[-1pt]{\scriptsize (0.87, 0.89)}} & \makecell{0.74\\[-1pt]{\scriptsize (0.63, 0.80)}} & \makecell{0.89\\[-1pt]{\scriptsize (0.85, 0.93)}} & \makecell{0.85\\[-1pt]{\scriptsize (0.78, 0.90)}} & \makecell{0.93\\[-1pt]{\scriptsize (0.91, 0.93)}} \\
Mis-Test & \makecell{0.63\\[-1pt]{\scriptsize [0.56, 0.65]}} & \makecell{0.58\\[-1pt]{\scriptsize [0.52, 0.63]}} & \makecell{0.77\\[-1pt]{\scriptsize (0.71, 0.82)}} & \makecell{0.86\\[-1pt]{\scriptsize (0.80, 0.96)}} & \makecell{0.97\\[-1pt]{\scriptsize (0.96, 0.98)}} & \makecell{0.79\\[-1pt]{\scriptsize (0.74, 0.89)}} & \makecell{0.97\\[-1pt]{\scriptsize (0.96, 0.98)}} & \makecell{0.76\\[-1pt]{\scriptsize (0.74, 0.78)}} & \makecell{0.79\\[-1pt]{\scriptsize (0.78, 0.80)}} \\
ILD & \makecell{0.29\\[-1pt]{\scriptsize [0.24, 0.29]}} & \makecell{0.27\\[-1pt]{\scriptsize [0.24, 0.29]}} & \makecell{1.00\\[-1pt]{\scriptsize (1.00, 1.00)}} & \makecell{1.00\\[-1pt]{\scriptsize (1.00, 1.00)}} & \makecell{1.00\\[-1pt]{\scriptsize (1.00, 1.00)}} & \makecell{1.00\\[-1pt]{\scriptsize (1.00, 1.00)}} & \makecell{1.00\\[-1pt]{\scriptsize (1.00, 1.00)}} & \makecell{1.00\\[-1pt]{\scriptsize (1.00, 1.00)}} & \makecell{1.00\\[-1pt]{\scriptsize (1.00, 1.00)}} \\
Nov. & \makecell{$-$0.01\\[-1pt]{\scriptsize [$-$0.03, $-$0.01]}} & \makecell{0.01\\[-1pt]{\scriptsize [$-$0.01, 0.03]}} & \makecell{1.00\\[-1pt]{\scriptsize (1.00, 1.00)}} & \makecell{1.00\\[-1pt]{\scriptsize (1.00, 1.00)}} & \makecell{1.00\\[-1pt]{\scriptsize (1.00, 1.00)}} & \makecell{1.00\\[-1pt]{\scriptsize (1.00, 1.00)}} & \makecell{1.00\\[-1pt]{\scriptsize (1.00, 1.00)}} & \makecell{1.00\\[-1pt]{\scriptsize (1.00, 1.00)}} & \makecell{1.00\\[-1pt]{\scriptsize (1.00, 1.00)}} \\
Mis-Train & \makecell{0.60\\[-1pt]{\scriptsize [0.54, 0.65]}} & \makecell{0.60\\[-1pt]{\scriptsize [0.58, 0.67]}} & \makecell{1.00\\[-1pt]{\scriptsize (1.00, 1.00)}} & \makecell{1.00\\[-1pt]{\scriptsize (1.00, 1.00)}} & \makecell{1.00\\[-1pt]{\scriptsize (1.00, 1.00)}} & \makecell{1.00\\[-1pt]{\scriptsize (1.00, 1.00)}} & \makecell{1.00\\[-1pt]{\scriptsize (1.00, 1.00)}} & \makecell{1.00\\[-1pt]{\scriptsize (1.00, 1.00)}} & \makecell{1.00\\[-1pt]{\scriptsize (1.00, 1.00)}} \\
Cov. & 0.58 & 0.60 & \makecell{1.00\\[-1pt]{\scriptsize (1.00, 1.00)}} & \makecell{1.00\\[-1pt]{\scriptsize (1.00, 1.00)}} & \makecell{1.00\\[-1pt]{\scriptsize (1.00, 1.00)}} & \makecell{1.00\\[-1pt]{\scriptsize (1.00, 1.00)}} & \makecell{1.00\\[-1pt]{\scriptsize (1.00, 1.00)}} & \makecell{1.00\\[-1pt]{\scriptsize (1.00, 1.00)}} & \makecell{1.00\\[-1pt]{\scriptsize (1.00, 1.00)}} \\

%% file: generated/tab_rq1_ci_test.tex
Metric & Log-Full & Log-Small & Uniform 1\% & Uniform 5\% & Uniform 16\% & Pop 1\% & Pop 16\% & Pos 1\% & Pos 16\% \\
\midrule
NDCG & \makecell{0.67\\[-1pt]{\scriptsize [0.63, 0.71]}} & \makecell{0.67\\[-1pt]{\scriptsize [0.65, 0.74]}} & \makecell{0.82\\[-1pt]{\scriptsize (0.80, 0.87)}} & \makecell{0.90\\[-1pt]{\scriptsize (0.89, 0.91)}} & \makecell{0.95\\[-1pt]{\scriptsize (0.93, 0.96)}} & \makecell{0.82\\[-1pt]{\scriptsize (0.80, 0.85)}} & \makecell{0.92\\[-1pt]{\scriptsize (0.91, 0.93)}} & \makecell{0.89\\[-1pt]{\scriptsize (0.89, 0.89)}} & \makecell{0.82\\[-1pt]{\scriptsize (0.82, 0.82)}} \\
Recall & \makecell{0.67\\[-1pt]{\scriptsize [0.58, 0.74]}} & \makecell{0.69\\[-1pt]{\scriptsize [0.60, 0.74]}} & \makecell{0.77\\[-1pt]{\scriptsize (0.76, 0.80)}} & \makecell{0.83\\[-1pt]{\scriptsize (0.82, 0.85)}} & \makecell{0.87\\[-1pt]{\scriptsize (0.85, 0.89)}} & \makecell{0.79\\[-1pt]{\scriptsize (0.71, 0.85)}} & \makecell{0.88\\[-1pt]{\scriptsize (0.87, 0.91)}} & \makecell{0.93\\[-1pt]{\scriptsize (0.91, 0.93)}} & \makecell{0.89\\[-1pt]{\scriptsize (0.89, 0.89)}} \\
Ser-Pop & \makecell{0.80\\[-1pt]{\scriptsize [0.74, 0.82]}} & \makecell{0.80\\[-1pt]{\scriptsize [0.76, 0.85]}} & \makecell{0.74\\[-1pt]{\scriptsize (0.71, 0.80)}} & \makecell{0.85\\[-1pt]{\scriptsize (0.85, 0.87)}} & \makecell{0.93\\[-1pt]{\scriptsize (0.91, 0.96)}} & \makecell{0.79\\[-1pt]{\scriptsize (0.76, 0.82)}} & \makecell{0.96\\[-1pt]{\scriptsize (0.96, 0.96)}} & \makecell{0.89\\[-1pt]{\scriptsize (0.89, 0.89)}} & \makecell{0.88\\[-1pt]{\scriptsize (0.87, 0.89)}} \\
SPADE & \makecell{0.12\\[-1pt]{\scriptsize [0.10, 0.16]}} & \makecell{0.16\\[-1pt]{\scriptsize [0.12, 0.19]}} & \makecell{0.69\\[-1pt]{\scriptsize (0.67, 0.74)}} & \makecell{0.79\\[-1pt]{\scriptsize (0.78, 0.80)}} & \makecell{0.79\\[-1pt]{\scriptsize (0.76, 0.80)}} & \makecell{0.89\\[-1pt]{\scriptsize (0.87, 0.93)}} & \makecell{0.78\\[-1pt]{\scriptsize (0.76, 0.80)}} & \makecell{0.90\\[-1pt]{\scriptsize (0.87, 0.96)}} & \makecell{0.93\\[-1pt]{\scriptsize (0.93, 0.93)}} \\
SPADE@k & \makecell{0.76\\[-1pt]{\scriptsize [0.71, 0.78]}} & \makecell{0.67\\[-1pt]{\scriptsize [0.63, 0.71]}} & \makecell{0.77\\[-1pt]{\scriptsize (0.76, 0.80)}} & \makecell{0.83\\[-1pt]{\scriptsize (0.82, 0.85)}} & \makecell{0.85\\[-1pt]{\scriptsize (0.85, 0.87)}} & \makecell{0.77\\[-1pt]{\scriptsize (0.76, 0.78)}} & \makecell{0.94\\[-1pt]{\scriptsize (0.93, 0.96)}} & \makecell{0.90\\[-1pt]{\scriptsize (0.89, 0.91)}} & \makecell{0.96\\[-1pt]{\scriptsize (0.93, 0.98)}} \\
ILD-Lk & \makecell{0.10\\[-1pt]{\scriptsize [$-$0.16, 0.32]}} & \makecell{0.14\\[-1pt]{\scriptsize [$-$0.12, 0.38]}} & \makecell{0.30\\[-1pt]{\scriptsize (0.14, 0.41)}} & \makecell{0.38\\[-1pt]{\scriptsize (0.30, 0.47)}} & \makecell{0.51\\[-1pt]{\scriptsize (0.47, 0.56)}} & \makecell{0.42\\[-1pt]{\scriptsize (0.30, 0.52)}} & \makecell{0.49\\[-1pt]{\scriptsize (0.47, 0.49)}} & \makecell{0.50\\[-1pt]{\scriptsize (0.34, 0.63)}} & \makecell{0.85\\[-1pt]{\scriptsize (0.85, 0.87)}} \\
ILD-Lk0 & \makecell{0.56\\[-1pt]{\scriptsize [0.49, 0.65]}} & \makecell{0.63\\[-1pt]{\scriptsize [0.54, 0.69]}} & \makecell{0.71\\[-1pt]{\scriptsize (0.67, 0.78)}} & \makecell{0.68\\[-1pt]{\scriptsize (0.65, 0.71)}} & \makecell{0.75\\[-1pt]{\scriptsize (0.71, 0.80)}} & \makecell{0.68\\[-1pt]{\scriptsize (0.65, 0.74)}} & \makecell{0.74\\[-1pt]{\scriptsize (0.74, 0.76)}} & \makecell{0.82\\[-1pt]{\scriptsize (0.82, 0.82)}} & \makecell{0.78\\[-1pt]{\scriptsize (0.78, 0.78)}} \\
ILD-Rel & \makecell{0.65\\[-1pt]{\scriptsize [0.60, 0.69]}} & \makecell{0.67\\[-1pt]{\scriptsize [0.60, 0.74]}} & \makecell{0.77\\[-1pt]{\scriptsize (0.69, 0.82)}} & \makecell{0.77\\[-1pt]{\scriptsize (0.74, 0.78)}} & \makecell{0.93\\[-1pt]{\scriptsize (0.91, 0.93)}} & \makecell{0.74\\[-1pt]{\scriptsize (0.71, 0.76)}} & \makecell{0.88\\[-1pt]{\scriptsize (0.87, 0.89)}} & \makecell{0.85\\[-1pt]{\scriptsize (0.85, 0.87)}} & \makecell{0.83\\[-1pt]{\scriptsize (0.82, 0.85)}} \\
Mis-Test & \makecell{$-$0.08\\[-1pt]{\scriptsize [$-$0.12, $-$0.01]}} & \makecell{$-$0.01\\[-1pt]{\scriptsize [$-$0.05, 0.05]}} & \makecell{$-$0.11\\[-1pt]{\scriptsize ($-$0.19, $-$0.05)}} & \makecell{0.01\\[-1pt]{\scriptsize ($-$0.01, 0.03)}} & \makecell{$-$0.01\\[-1pt]{\scriptsize ($-$0.01, $-$0.01)}} & \makecell{$-$0.05\\[-1pt]{\scriptsize ($-$0.08, $-$0.01)}} & \makecell{$-$0.04\\[-1pt]{\scriptsize ($-$0.05, $-$0.03)}} & \makecell{$-$0.13\\[-1pt]{\scriptsize ($-$0.14, $-$0.10)}} & \makecell{0.65\\[-1pt]{\scriptsize (0.65, 0.65)}} \\
ILD & \makecell{$-$0.11\\[-1pt]{\scriptsize [$-$0.15, $-$0.07]}} & \makecell{$-$0.11\\[-1pt]{\scriptsize [$-$0.15, $-$0.07]}} & \makecell{0.16\\[-1pt]{\scriptsize (0.15, 0.18)}} & \makecell{0.33\\[-1pt]{\scriptsize (0.31, 0.35)}} & \makecell{0.54\\[-1pt]{\scriptsize (0.53, 0.55)}} & \makecell{0.25\\[-1pt]{\scriptsize (0.20, 0.31)}} & \makecell{0.57\\[-1pt]{\scriptsize (0.55, 0.60)}} & \makecell{0.36\\[-1pt]{\scriptsize (0.33, 0.38)}} & \makecell{0.93\\[-1pt]{\scriptsize (0.93, 0.93)}} \\
Nov. & \makecell{$-$0.12\\[-1pt]{\scriptsize [$-$0.14, $-$0.12]}} & \makecell{$-$0.12\\[-1pt]{\scriptsize [$-$0.14, $-$0.12]}} & \makecell{0.45\\[-1pt]{\scriptsize (0.45, 0.45)}} & \makecell{0.69\\[-1pt]{\scriptsize (0.67, 0.71)}} & \makecell{0.69\\[-1pt]{\scriptsize (0.69, 0.69)}} & \makecell{0.44\\[-1pt]{\scriptsize (0.41, 0.45)}} & \makecell{0.65\\[-1pt]{\scriptsize (0.65, 0.65)}} & \makecell{0.35\\[-1pt]{\scriptsize (0.34, 0.36)}} & \makecell{0.61\\[-1pt]{\scriptsize (0.58, 0.63)}} \\
Mis-Train & \makecell{0.54\\[-1pt]{\scriptsize [0.49, 0.65]}} & \makecell{0.49\\[-1pt]{\scriptsize [0.43, 0.60]}} & \makecell{0.33\\[-1pt]{\scriptsize (0.27, 0.41)}} & \makecell{0.47\\[-1pt]{\scriptsize (0.45, 0.47)}} & \makecell{0.46\\[-1pt]{\scriptsize (0.43, 0.47)}} & \makecell{0.43\\[-1pt]{\scriptsize (0.41, 0.45)}} & \makecell{0.34\\[-1pt]{\scriptsize (0.32, 0.36)}} & \makecell{0.42\\[-1pt]{\scriptsize (0.41, 0.45)}} & \makecell{0.91\\[-1pt]{\scriptsize (0.89, 0.93)}} \\
Cov. & 0.67 & 0.67 & \makecell{0.75\\[-1pt]{\scriptsize (0.74, 0.76)}} & \makecell{0.82\\[-1pt]{\scriptsize (0.80, 0.85)}} & \makecell{0.85\\[-1pt]{\scriptsize (0.83, 0.87)}} & \makecell{0.69\\[-1pt]{\scriptsize (0.67, 0.72)}} & \makecell{0.74\\[-1pt]{\scriptsize (0.74, 0.76)}} & \makecell{0.79\\[-1pt]{\scriptsize (0.78, 0.80)}} & \makecell{0.82\\[-1pt]{\scriptsize (0.82, 0.82)}} \\

%% file: generated/tab_rq1_ci_neg100.tex
Metric & Log-Full & Log-Small & Uniform 1\% & Uniform 5\% & Uniform 16\% & Pop 1\% & Pop 16\% & Pos 1\% & Pos 16\% \\
\midrule
NDCG & \makecell{0.47\\[-1pt]{\scriptsize [0.43, 0.54]}} & \makecell{0.71\\[-1pt]{\scriptsize [0.67, 0.74]}} & \makecell{0.87\\[-1pt]{\scriptsize (0.82, 0.91)}} & \makecell{0.88\\[-1pt]{\scriptsize (0.85, 0.91)}} & \makecell{0.91\\[-1pt]{\scriptsize (0.89, 0.93)}} & \makecell{0.82\\[-1pt]{\scriptsize (0.80, 0.85)}} & \makecell{0.89\\[-1pt]{\scriptsize (0.89, 0.89)}} & \makecell{0.89\\[-1pt]{\scriptsize (0.87, 0.91)}} & \makecell{0.93\\[-1pt]{\scriptsize (0.93, 0.93)}} \\
Recall & \makecell{0.74\\[-1pt]{\scriptsize [0.63, 0.76]}} & \makecell{0.76\\[-1pt]{\scriptsize [0.67, 0.78]}} & \makecell{0.82\\[-1pt]{\scriptsize (0.78, 0.85)}} & \makecell{0.88\\[-1pt]{\scriptsize (0.87, 0.89)}} & \makecell{0.91\\[-1pt]{\scriptsize (0.89, 0.93)}} & \makecell{0.77\\[-1pt]{\scriptsize (0.76, 0.80)}} & \makecell{0.89\\[-1pt]{\scriptsize (0.87, 0.91)}} & \makecell{0.88\\[-1pt]{\scriptsize (0.85, 0.89)}} & \makecell{0.91\\[-1pt]{\scriptsize (0.91, 0.91)}} \\
Ser-Pop & \makecell{0.63\\[-1pt]{\scriptsize [0.56, 0.69]}} & \makecell{0.85\\[-1pt]{\scriptsize [0.80, 0.87]}} & \makecell{0.86\\[-1pt]{\scriptsize (0.85, 0.87)}} & \makecell{0.95\\[-1pt]{\scriptsize (0.93, 0.96)}} & \makecell{0.96\\[-1pt]{\scriptsize (0.96, 0.96)}} & \makecell{0.78\\[-1pt]{\scriptsize (0.74, 0.85)}} & \makecell{0.93\\[-1pt]{\scriptsize (0.91, 0.96)}} & \makecell{0.90\\[-1pt]{\scriptsize (0.87, 0.93)}} & \makecell{0.94\\[-1pt]{\scriptsize (0.93, 0.96)}} \\
SPADE & \makecell{0.10\\[-1pt]{\scriptsize [0.01, 0.12]}} & \makecell{0.08\\[-1pt]{\scriptsize [0.03, 0.12]}} & \makecell{0.77\\[-1pt]{\scriptsize (0.76, 0.78)}} & \makecell{0.74\\[-1pt]{\scriptsize (0.74, 0.74)}} & \makecell{0.81\\[-1pt]{\scriptsize (0.80, 0.82)}} & \makecell{0.85\\[-1pt]{\scriptsize (0.82, 0.87)}} & \makecell{0.79\\[-1pt]{\scriptsize (0.78, 0.80)}} & \makecell{0.71\\[-1pt]{\scriptsize (0.67, 0.78)}} & \makecell{0.82\\[-1pt]{\scriptsize (0.76, 0.87)}} \\
SPADE@k & \makecell{0.69\\[-1pt]{\scriptsize [0.67, 0.78]}} & \makecell{0.76\\[-1pt]{\scriptsize [0.71, 0.80]}} & \makecell{0.87\\[-1pt]{\scriptsize (0.85, 0.89)}} & \makecell{0.88\\[-1pt]{\scriptsize (0.87, 0.89)}} & \makecell{0.91\\[-1pt]{\scriptsize (0.89, 0.93)}} & \makecell{0.80\\[-1pt]{\scriptsize (0.78, 0.82)}} & \makecell{0.91\\[-1pt]{\scriptsize (0.91, 0.91)}} & \makecell{0.87\\[-1pt]{\scriptsize (0.85, 0.89)}} & \makecell{0.89\\[-1pt]{\scriptsize (0.87, 0.91)}} \\
ILD-Lk & \makecell{0.49\\[-1pt]{\scriptsize [0.00, 0.63]}} & \makecell{0.79\\[-1pt]{\scriptsize [0.29, 0.87]$^{*}$}} & \makecell{0.22\\[-1pt]{\scriptsize ($-$0.33, 0.67)$^{*}$}} & \makecell{0.26\\[-1pt]{\scriptsize (0.07, 0.43)$^{*}$}} & \makecell{0.36\\[-1pt]{\scriptsize (0.29, 0.43)$^{*}$}} & \makecell{$-$0.40\\[-1pt]{\scriptsize ($-$0.60, $-$0.20)$^{*}$}} & \makecell{0.56\\[-1pt]{\scriptsize (0.47, 0.61)$^{*}$}} & \makecell{$-$0.05\\[-1pt]{\scriptsize ($-$0.21, 0.14)$^{*}$}} & \makecell{0.85\\[-1pt]{\scriptsize (0.82, 0.89)$^{*}$}} \\
ILD-Lk0 & \makecell{0.43\\[-1pt]{\scriptsize [0.36, 0.52]}} & \makecell{0.60\\[-1pt]{\scriptsize [0.52, 0.69]}} & \makecell{0.72\\[-1pt]{\scriptsize (0.69, 0.77)}} & \makecell{0.73\\[-1pt]{\scriptsize (0.71, 0.74)}} & \makecell{0.74\\[-1pt]{\scriptsize (0.71, 0.76)}} & \makecell{0.83\\[-1pt]{\scriptsize (0.80, 0.89)}} & \makecell{0.92\\[-1pt]{\scriptsize (0.91, 0.93)}} & \makecell{0.88\\[-1pt]{\scriptsize (0.87, 0.89)}} & \makecell{0.90\\[-1pt]{\scriptsize (0.89, 0.91)}} \\
ILD-Rel & \makecell{0.41\\[-1pt]{\scriptsize [0.34, 0.45]}} & \makecell{0.71\\[-1pt]{\scriptsize [0.60, 0.78]}} & \makecell{0.77\\[-1pt]{\scriptsize (0.74, 0.78)}} & \makecell{0.79\\[-1pt]{\scriptsize (0.77, 0.80)}} & \makecell{0.84\\[-1pt]{\scriptsize (0.78, 0.89)}} & \makecell{0.74\\[-1pt]{\scriptsize (0.73, 0.76)}} & \makecell{0.88\\[-1pt]{\scriptsize (0.85, 0.89)}} & \makecell{0.87\\[-1pt]{\scriptsize (0.85, 0.89)}} & \makecell{0.90\\[-1pt]{\scriptsize (0.87, 0.91)}} \\
Mis-Test & \makecell{0.54\\[-1pt]{\scriptsize [0.45, 0.56]}} & \makecell{0.58\\[-1pt]{\scriptsize [0.54, 0.63]}} & \makecell{0.17\\[-1pt]{\scriptsize (0.14, 0.21)}} & \makecell{0.36\\[-1pt]{\scriptsize (0.32, 0.38)}} & \makecell{0.65\\[-1pt]{\scriptsize (0.60, 0.69)}} & \makecell{0.19\\[-1pt]{\scriptsize (0.16, 0.21)}} & \makecell{0.60\\[-1pt]{\scriptsize (0.58, 0.63)}} & \makecell{$-$0.04\\[-1pt]{\scriptsize ($-$0.05, $-$0.01)}} & \makecell{0.62\\[-1pt]{\scriptsize (0.60, 0.63)}} \\
ILD & \makecell{0.11\\[-1pt]{\scriptsize [0.09, 0.15]}} & \makecell{0.18\\[-1pt]{\scriptsize [0.13, 0.22]}} & \makecell{0.40\\[-1pt]{\scriptsize (0.38, 0.42)}} & \makecell{0.60\\[-1pt]{\scriptsize (0.57, 0.62)}} & \makecell{0.82\\[-1pt]{\scriptsize (0.82, 0.82)}} & \makecell{0.41\\[-1pt]{\scriptsize (0.38, 0.42)}} & \makecell{0.82\\[-1pt]{\scriptsize (0.82, 0.82)}} & \makecell{0.52\\[-1pt]{\scriptsize (0.51, 0.53)}} & \makecell{0.91\\[-1pt]{\scriptsize (0.91, 0.91)}} \\
Nov. & \makecell{$-$0.05\\[-1pt]{\scriptsize [$-$0.08, $-$0.05]}} & \makecell{0.08\\[-1pt]{\scriptsize [0.03, 0.08]}} & \makecell{0.66\\[-1pt]{\scriptsize (0.65, 0.69)}} & \makecell{0.69\\[-1pt]{\scriptsize (0.69, 0.69)}} & \makecell{0.84\\[-1pt]{\scriptsize (0.82, 0.85)}} & \makecell{0.66\\[-1pt]{\scriptsize (0.65, 0.67)}} & \makecell{0.85\\[-1pt]{\scriptsize (0.85, 0.87)}} & \makecell{0.67\\[-1pt]{\scriptsize (0.67, 0.67)}} & \makecell{0.96\\[-1pt]{\scriptsize (0.96, 0.96)}} \\
Mis-Train & \makecell{0.54\\[-1pt]{\scriptsize [0.49, 0.58]}} & \makecell{0.58\\[-1pt]{\scriptsize [0.56, 0.65]}} & \makecell{0.52\\[-1pt]{\scriptsize (0.49, 0.56)}} & \makecell{0.55\\[-1pt]{\scriptsize (0.54, 0.58)}} & \makecell{0.68\\[-1pt]{\scriptsize (0.67, 0.69)}} & \makecell{0.55\\[-1pt]{\scriptsize (0.54, 0.56)}} & \makecell{0.70\\[-1pt]{\scriptsize (0.67, 0.74)}} & \makecell{0.47\\[-1pt]{\scriptsize (0.45, 0.49)}} & \makecell{0.91\\[-1pt]{\scriptsize (0.91, 0.91)}} \\
Cov. & 0.60 & 0.66 & \makecell{0.88\\[-1pt]{\scriptsize (0.87, 0.89)}} & \makecell{0.86\\[-1pt]{\scriptsize (0.83, 0.89)}} & \makecell{0.85\\[-1pt]{\scriptsize (0.85, 0.87)}} & \makecell{0.83\\[-1pt]{\scriptsize (0.78, 0.85)}} & \makecell{0.84\\[-1pt]{\scriptsize (0.80, 0.87)}} & \makecell{0.85\\[-1pt]{\scriptsize (0.83, 0.87)}} & \makecell{0.89\\[-1pt]{\scriptsize (0.85, 0.92)}} \\

%% file: generated/tab_spade.tex
Model & \multicolumn{2}{c}{SPADE of hits} & \multicolumn{2}{c}{Hit popularity pct.} & \multicolumn{2}{c}{Hits per user} \\
\cmidrule(lr){2-3}\cmidrule(lr){4-5}\cmidrule(lr){6-7}
 & Fully obs. & Log-Small & Fully obs. & Log-Small & Fully obs. & Log-Small \\
\midrule
pop\mbox{-}all & 0.02 & 0.03 & 1.00 & 0.98 & 0.71 & 0.03 \\
pop\mbox{-}pos & 0.11 & 0.10 & 0.81 & 0.70 & 5.99 & 0.12 \\
itemmean\mbox{-}all & 0.14 & 0.41 & 0.74 & 0.37 & 6.57 & 0.29 \\
itemmean\mbox{-}pos & 0.14 & 0.55 & 0.74 & 0.19 & 6.58 & 0.47 \\
itemknn\mbox{-}all & 0.11 & 0.01 & 0.60 & 0.96 & 0.23 & 0.03 \\
itemknn\mbox{-}pos & 0.15 & 0.13 & 0.70 & 0.57 & 5.54 & 0.19 \\
userknn\mbox{-}all & 0.31 & 0.03 & 0.45 & 0.89 & 0.28 & 0.04 \\
userknn\mbox{-}pos & 0.13 & 0.11 & 0.76 & 0.60 & 5.37 & 0.19 \\
ease\mbox{-}all & 0.24 & 0.10 & 0.64 & 0.69 & 0.42 & 0.03 \\
ease\mbox{-}pos & 0.13 & 0.13 & 0.75 & 0.60 & 4.34 & 0.16 \\
wmf\mbox{-}all & 0.20 & 0.07 & 0.54 & 0.70 & 0.51 & 0.04 \\
wmf\mbox{-}pos & 0.14 & 0.13 & 0.74 & 0.58 & 3.74 & 0.17 \\
bpr\mbox{-}all & 0.10 & 0.09 & 0.63 & 0.61 & 0.52 & 0.04 \\
bpr\mbox{-}pos & 0.12 & 0.14 & 0.74 & 0.56 & 5.67 & 0.20 \\